\documentclass[a4paper,USenglish,cleveref,autoref]{lipics-v2021}

\pdfoutput=1 %
\hideLIPIcs  %

\usepackage{mathtools}
\usepackage{array,booktabs,tabularx}
\usepackage{tikz}
\usetikzlibrary{patterns,arrows,arrows.meta,calc,shapes,shadows,decorations.pathmorphing,decorations.pathreplacing,automata,shapes.multipart,positioning,shapes.geometric,fit,circuits,trees,shapes.gates.logic.US,fit,backgrounds,decorations.text,topaths}
\usepackage{nicefrac}
\usepackage{comment}

\nolinenumbers

\usepackage{todonotes}
\usepackage{marginfix,marginnote}

\newtheorem{problem}{Problem}

\newcommand{\bR}{\mathbb{R}}
\newcommand{\bQ}{\mathbb{Q}}
\newcommand{\bZ}{\mathbb{Z}}
\newcommand{\cD}{\mathcal{D}}
\newcommand{\cM}{\mathcal{M}}
\newcommand{\cU}{\mathcal{U}}
\newcommand{\PiMD}{\Pi^{\mathrm{MD}}}
\newcommand{\PiMR}{\Pi^{\mathrm{MR}}}
\newcommand{\vertices}{\operatorname{vert}}

\newcommand{\T}{\mathord{\top}}
\newcommand{\sinit}{s_0}
\newcommand{\sP}{\mathsf{P}}
\newcommand{\sNP}{\mathsf{NP}}
\newcommand{\scoNP}{\mathsf{coNP}}
\newcommand{\sPSPACE}{\mathsf{PSPACE}}
\newcommand{\sEXPTIME}{\mathsf{EXPTIME}}
\newcommand{\sSQRS}{\mathsf{SQRS}_{\pm}}
\newcommand{\sCSG}{\mathsf{CSG}}
\newcommand{\sPOSSLP}{\mathsf{PosSLP}}
\newcommand{\norminf}[1]{\lVert #1\rVert_{\infty}}

\renewcommand\vec{\boldsymbol}

\title{The Complete Computational Complexity of Discounted Robust Markov Decision Processes} %

\titlerunning{The Complete Computational Complexity of Robust Markov Decision Processes} %

\author{Marnix Suilen}{University of Antwerp, Belgium}{marnix.suilen@uantwerpen.be}{https://orcid.org/0000-0003-2163-3504}{FWO Junior Postdoctoral Fellowship ``IDEAS in POMDPs'' (12ALH27N).}%

\author{Guillermo A. P\'{e}rez}{University of Antwerp, Belgium}{guillermo.perez@uantwerpen.be}{https://orcid.org/0000-0002-1200-4952}{}%

\authorrunning{M. Suilen and G.\,A. P\'{e}rez} %

\Copyright{Marnix Suilen and Guillermo A. P\'{e}rez}
\AtBeginDocument{\hypersetup{pdfsubject={Exact threshold problems for discounted robust Markov decision processes}}}

\ccsdesc[500]{Theory of computation~Markov decision processes}

\keywords{Robust Markov decision processes} %

\category{} %

\relatedversion{} %

\funding{This work was supported by the Belgian FWO-FNRS ``SynthEx'' (G0AH524N) project.}%

\EventEditors{John Q. Open and Joan R. Access}
\EventNoEds{2}
\EventLongTitle{42nd Conference on Very Important Topics (CVIT 2016)}
\EventShortTitle{CVIT 2016}
\EventAcronym{CVIT}
\EventYear{2016}
\EventDate{December 24--27, 2016}
\EventLocation{Little Whinging, United Kingdom}
\EventLogo{}
\SeriesVolume{42}
\ArticleNo{23}

\begin{document}

\maketitle

\begin{abstract}
We study the computational complexity of robust Markov decision processes (RMDPs).
In an RMDP, the agent selects actions while an adversarial nature 
chooses a transition function from an uncertainty set, represented as a rational convex polytope given by halfspaces.
The \emph{robust policy existence} problem asks whether one
randomized history-dependent policy can guarantee expected discounted
reward of at least a given threshold, for every such choice in the uncertainty set.
If nature chooses independently for each state-action pair, the RMDP is $(s,a)$-rectangular and the problem
is $\sP$-complete. 
We compute the exact value and an optimal policy in
polynomial time even for a binary-encoded discount factor. If nature's choices
are independent across states but may be coupled across actions, the RMDP is $s$-rectangular and the
problem is $\sPOSSLP$-complete. The same holds for the discounted
value-threshold problem for concurrent stochastic games. Both
$\sPOSSLP$-completeness results hold for every fixed rational discount
factor in $(0,1)$.
With dependencies across states, the RMDP is non-rectangular and policy existence is undecidable, specifically co-r.e.-complete
even for two actions and a fixed discount. 
We show that it is nonetheless possible to approximate the value
to arbitrary precision, although attaining it may require infinite
memory.
Finally, we also consider finite-memory policies represented by
finite-state controllers (FSCs) for non-rectangular RMDPs.
Deciding whether a given rational FSC meets the threshold is
$\forall\bR$-complete. For $k$ given in unary, deciding whether some
randomized FSC with at most $k$ memory states meets the threshold is
$\exists\forall\bR$-complete. The latter problem allows arbitrary real
probabilities.
\end{abstract}

\section{Introduction}
Markov decision processes (MDPs) model sequential decision-making under
uncertainty~\cite{DBLP:journals/sttt/BadingsSSJ23}. In a finite discounted MDP with known transition probabilities,
we can compute an optimal policy and its value in polynomial time by
linear programming~\cite{Puterman1994}.
In practice, transition probabilities are often estimated from data, for
example in reinforcement learning~\cite{JakschEtAl2010} and statistical
model checking~\cite{AshokEtAl2019}. Even small estimation errors can
substantially affect the performance of a policy that is optimal for the
estimated model~\cite{WiesemannEtAl2013}. \emph{Robust} Markov decision
processes (RMDPs) account for these errors by specifying an \emph{uncertainty
set} of possible transition functions~\cite{Iyengar2005,NilimElGhaoui2005,WiesemannEtAl2013,DBLP:conf/birthday/SuilenBB0025}. 
The agent seeks a policy that
maximizes its worst-case expected discounted reward over this set.
RMDPs can be interpreted as a game between an agent that selects actions to maximize its expected discounted reward and an adversarial nature that chooses transition functions from the uncertainty set.

\smallskip
\noindent\textbf{Semantics.}
There are several semantics for RMDPs that determine when nature is allowed to choose.
Under \emph{dynamic semantics}, the agent and nature play alternately, with nature observing the agent's actions and the agent observing successor states.
Under \emph{concurrent-game semantics}, nature observes the agent's
current distribution over actions at each step and chooses a transition
function before the agent samples its action.
Finally, under \emph{static semantics}, nature chooses
one transition function before the run and uses it throughout. The agent
observes the states it visits and its own actions. These observations can
reveal information about nature's hidden choice. 

\smallskip
\noindent\textbf{Rectangularity.} 
\emph{Rectangularity} determines whether nature's choices at states or state-action pairs are independent from each other.
More precisely, each state-action pair has a \emph{transition row} giving the distribution over successor states, and rectangularity specifies which rows nature may choose independently. 
Under \emph{$(s,a)$-rectangular} uncertainty, all rows are independent.
Under \emph{$s$-rectangular} uncertainty, the choices at different states are independent, but the distributions for actions at the same state may be coupled. 
\emph{Non-rectangular} uncertainty couples choices across states.
Figure~\ref{fig:ex:RMDP} illustrates the coupling between two distributions at different actions ($s$-rectangular, Figure~\ref{fig:ex:RMDP:s-rec}) and at different states (non-rectangular, Figure~\ref{fig:ex:RMDP:non-rec}).
We use the \emph{halfspace representation} of uncertainty polytopes.
The input gives a system of rational linear inequalities for each
state-action pair under $(s,a)$-rectangularity, for each state under
$s$-rectangularity, and for the entire uncertainty set in the
non-rectangular case.

\begin{figure}[t]
    \centering

\begin{subfigure}[t]{0.45\textwidth}
\centering
\begin{tikzpicture}[>=stealth,
    action/.style={minimum size=1mm,inner sep=0pt,fill=black,circle}]
    \node[state] (s0) at (0,0) {$s_0$};
    \node[action] (s0a1) at ($(s0) + (0.8,0.6)$) {};
    \node[action] (s0a2) at ($(s0) + (0.8,-0.6)$) {};

    \node[state] (s1) at ($(s0) + (2.5,1)$) {$s_1$};

    \node[action] (s1a1) at ($(s1) + (1,0)$) {};
    \node[draw=none, right=-1mm of s1a1] (s1a1name){$a_1$};

    \node[state] (s3) at ($(s0) + (1.2,-2)$) {$s_3$};
    \node[action] (s3a2) at ($(s3) + (0,-1)$) {};
    \node[draw=none, below=-1mm of s3a2] (s3a2name) {$a_2$};

    \draw[<-] (s0.west) -- +(-0.3,0);
    \draw (s0) -- node[above]{$a_1$} (s0a1);
    \draw (s0) -- node[below]{$a_2$} (s0a2);

    \draw[->] (s0a1) edge[bend left=20]node[above]{${y}$} (s1);
    \draw[->] (s0a1) edge[bend left=45]node[right]{$z$} (s0);
    \draw[->] (s0a2) edge[bend left=-20]node[below]{$y$} (s1);
    \draw[->] (s0a2) edge[bend left=10]node[left]{$z$} (s3);

    \draw (s1) -- (s1a1);
    \draw (s3) -- (s3a2);

    \draw[->] (s1a1) edge[bend right = 45]node[above]{$x_3$} (s1);
    \draw[->] (s1a1) edge[bend left = 45]node[right]{$x_4$} (s3);

    \draw[->] (s3a2) edge[bend left = 45]node[left]{${x_6}$} (s0);
    \draw[->] (s3a2) edge[bend right = 45]node[right]{$x_5$} (s3);
\end{tikzpicture}
    \caption{In this $s$-rectangular RMDP, the two actions at $s_0$ share the probabilities $y$ and $z$.}
    \label{fig:ex:RMDP:s-rec}
\end{subfigure}
\hspace{1em}
\begin{subfigure}[t]{0.45\textwidth}
\centering
\begin{tikzpicture}[>=stealth,
    action/.style={minimum size=1mm,inner sep=0pt,fill=black,circle}]
    \node[state] (s0) at (0,0) {$s_0$};
    \node[action] (s0a1) at ($(s0) + (0.8,0.6)$) {};
    \node[action] (s0a2) at ($(s0) + (0.8,-0.6)$) {};

    \node[state] (s1) at ($(s0) + (2.5,1)$) {$s_1$};

    \node[action] (s1a1) at ($(s1) + (1,0)$) {};
    \node[draw=none, right=-1mm of s1a1] (s1a1name){$a_1$};

    \node[state] (s3) at ($(s0) + (1.2,-2)$) {$s_3$};
    \node[action] (s3a2) at ($(s3) + (0,-1)$) {};
    \node[draw=none, below=-1mm of s3a2] (s3a2name) {$a_2$};

    \draw[<-] (s0.west) -- +(-0.3,0);
    \draw (s0) -- node[above]{$a_1$} (s0a1);
    \draw (s0) -- node[below]{$a_2$} (s0a2);

    \draw[->] (s0a1) edge[bend left=20]node[above]{${y}$} (s1);
        \draw[->] (s0a1) edge[bend left=45]node[right]{$z$} (s0);
    \draw[->] (s0a2) edge[bend left=-20]node[below]{$x_1$} (s1);
    \draw[->] (s0a2) edge[bend left=10]node[left]{$x_2$} (s3);

    \draw (s1) -- (s1a1);
    \draw (s3) -- (s3a2);

    \draw[->] (s1a1) edge[bend right = 45]node[above]{$x_3$} (s1);
    \draw[->] (s1a1) edge[bend left = 45]node[right]{$x_4$} (s3);

    \draw[->] (s3a2) edge[bend left = 45]node[left]{${y}$} (s0);
    \draw[->] (s3a2) edge[bend right = 45]node[right]{$z$} (s3);
\end{tikzpicture}
    \caption{In this non-rectangular RMDP, actions at $s_0$ and $s_3$ share the probabilities $y$ and $z$.}
    \label{fig:ex:RMDP:non-rec}
\end{subfigure}
\caption{Coupling of transition distributions within and across states.
Each black dot represents an action. Its outgoing edges carry nonnegative
probabilities that sum to one.}
\label{fig:ex:RMDP}

\end{figure}

\smallskip
\noindent\textbf{Decision problem.}
In this paper, we study the computational complexity of the following decision problem.
For a rational threshold $\kappa$, the \emph{robust policy existence} problem asks whether
one policy guarantees expected discounted reward at least $\kappa$ from
the initial state for every admissible transition function. Policies
may randomize and use the entire history of observed states and actions.
We study this problem under static semantics for all three forms of
rectangularity.
Under concurrent-game and dynamic semantics, the optimal values equal
the static optimal values of the $s$-rectangular and $(s,a)$-rectangular
hulls, respectively. For each hull, we construct in polynomial time a
rectangular RMDP with the same optimal values. The construction uses
copies of the original states and polynomial-size local halfspace
descriptions (Theorem~\ref{thm:semantics-rectangular-hulls}).

\smallskip
\noindent\textbf{Previous results.}
For $(s,a)$-rectangular RMDPs with a fixed discount factor, robust
policy iteration runs in polynomial time for rational halfspace
inputs~\cite{SuilenPerez2026} and in strongly polynomial time for
$L_\infty$ uncertainty~\cite{DBLP:conf/colt/AsadiCGKMP26}. The iteration
bounds can be exponential in the bit length of the discount factor.
For $s$-rectangular RMDPs, a gap remained between the
$\sP$-hardness inherited from the $(s,a)$-rectangular case and the
$\exists\forall\bR$ upper bound given by the proof of
$\sPSPACE$ membership~\cite{SuilenPerez2026}. For non-rectangular
RMDPs with polyhedral uncertainty sets, Wiesemann et
al.~\cite{WiesemannEtAl2013} showed that computing the
worst-case expected discounted reward of a given memoryless policy is already $\sNP$-hard. 
Their reduction uses a single action, so the same lower
bound holds for computing the optimal value. An upper bound, or even decidability, of unrestricted policy existence remained open.

\subsection*{Contributions}
We close these complexity gaps for all three forms of rectangularity in RMDPs.
Specifically, we prove the following complexity and undecidability results.
\begin{enumerate}
    \item \textbf{$(s,a)$-rectangular RMDPs. }
    Policy existence is $\sP$-complete under $(s,a)$-rectangularity
    (Theorem~\ref{thm:sa-rmdp-oracle-polynomial}). We compute the exact
    optimal value, an optimal memoryless deterministic policy, and a
    worst-case transition function in polynomial time even when the
    discount factor is given in binary.

    Chatterjee et al.~\cite{ChatterjeeEtAl2024} reduce
    the problem to a turn-based game with one choice per listed vertex.
    A polytope given by halfspaces can have exponentially many vertices. We evaluate the robust Bellman operator directly by
    linear programming and approximate its fixed point using an oracle
    theorem~\cite{OpenAI2026LP}. A denominator bound lets us recover the
    exact value. As an application, we prove $\sP$-completeness of the
    threshold problem for discounted bisimulation metrics on ordinary MDPs
    (Corollary~\ref{cor:bisimulation}).

    \item \textbf{$s$-rectangular RMDPs.}
    Under $s$-rectangularity, evaluating a rational memoryless randomized
    policy is $\sP$-complete (Theorem~\ref{thm:srect-policy-evaluation-complete}).
    In a three-state example of Zhong and
    Ye~\cite{DBLP:journals/corr/abs-2610-02131}, the
    value is irrational and every optimal memoryless policy requires
    irrational action probabilities. We prove that policy existence
    and the discounted value-threshold problem for concurrent stochastic
    games are both $\sPOSSLP$-complete (Theorem~\ref{thm:srect-posslp-complete}).
    This holds for a binary-encoded discount factor and for every fixed
    rational discount factor in $(0,1)$. The problem $\sPOSSLP$ asks
    whether an integer straight-line program has positive output.
    Thus, a polynomial-time algorithm for either threshold problem
    would give one for $\sPOSSLP$, and conversely.

    We reduce the RMDP and game problems to each other in polynomial time
    (Theorem~\ref{thm:srect-concurrent-games}). A mixed move of the
    minimizing player specifies all transition rows at a state.
    Conversely, extra actions of the maximizing player enforce the
    halfspace constraints on those rows. To decide the game threshold,
    we compute an approximation accurate to exponentially many bits
    and represent it by polynomial-size straight-line programs.
    We also obtain $\sPOSSLP$-completeness for the reachability
    value-threshold problem in stopping concurrent stochastic games
    (Corollary~\ref{cor:srect-stopping-games}).

    \item \textbf{Non-rectangular RMDPs.}
    For non-rectangular RMDPs, unrestricted policy existence is
    co-r.e.-complete (Corollary~\ref{cor:nonrect-exact-complete}).
    Our reduction forces a policy to match the expected terminal score
    of a probabilistic automaton on every word in a fixed block order.
    Hardness holds with two actions, discount factor $\nicefrac{1}{2}$,
    rewards in $\{-1,0,1\}$, and threshold zero.

    We can still approximate the value to arbitrary precision and
    decide the threshold problem under a promised positive gap
    (Theorem~\ref{thm:nonrect-effective-approximation}). Attaining the
    optimal value may require infinite memory, even in a ten-state RMDP
    whose uncertainty set is a line segment with rational endpoints
    (Appendix~\ref{app:line-segment-memory}).
    Evaluating a given rational finite-state controller is
    $\forall\bR$-complete. For $k$ given in unary, deciding whether
    some randomized controller with at most $k$ memory states and
    arbitrary real probabilities meets the threshold is $\exists\forall\bR$-complete
    (Theorem~\ref{thm:nonrect-fsc-complete}).
\end{enumerate}
Table~\ref{tab:complexity-summary} summarizes our results.

\begin{table}[t]
\centering
\caption{Complexity of robust discounted-reward problems under static
semantics. MR stands for memoryless randomized, FSC for finite-state
controller, and co-r.e.\ for co-recursively enumerable.}
\label{tab:complexity-summary}
\setlength{\tabcolsep}{4pt}
\renewcommand{\arraystretch}{1.15}
\begin{tabularx}{\textwidth}{@{}l>{\raggedright\arraybackslash}Xl@{}}
\toprule
\textbf{Uncertainty} & \textbf{Problem} & \textbf{Complexity} \\
\midrule
$(s,a)$-rectangular
  & Unrestricted policy existence
  & $\sP$-complete (Theorem~\ref{thm:sa-rmdp-oracle-polynomial}) \\
\midrule
$s$-rectangular
  & Evaluation of a fixed rational MR policy
  & $\sP$-complete (Theorem~\ref{thm:srect-policy-evaluation-complete}) \\
\addlinespace[2pt]
  & Unrestricted policy existence
  & $\sPOSSLP$-complete (Theorem~\ref{thm:srect-posslp-complete}) \\
\midrule
Non-rectangular
  & Evaluation of a fixed rational MR policy or rational FSC
  & $\forall\bR$-complete (Theorem~\ref{thm:nonrect-fsc-complete}) \\
\addlinespace[2pt]
  & Existence of an MR policy or an FSC with a unary memory bound
  & $\exists\forall\bR$-complete (Theorem~\ref{thm:nonrect-fsc-complete}) \\
\addlinespace[2pt]
  & Unrestricted policy existence
  & co-r.e.-complete (Corollary~\ref{cor:nonrect-exact-complete}) \\
\bottomrule
\end{tabularx}
\end{table}

\subsection*{Related Work}

\noindent\textbf{Rectangular RMDPs.}
For a fixed discount factor, Wiesemann et al.~\cite{WiesemannEtAl2013}
gave polynomial-time approximation algorithms for policy evaluation and
optimization under both $(s,a)$- and $s$-rectangularity.
For $(s,a)$-rectangular RMDPs, Zhong and
Ye~\cite{DBLP:journals/corr/abs-2610-02131} encode policy
iteration in a linear program whose size is polynomial for a fixed
discount factor. When the discount factor is part of the input,
Suilen and P\'{e}rez~\cite{SuilenPerez2026} established parity-game
hardness and membership in $\sNP$ for exact policy existence.
Membership in $\scoNP$ follows by exhibiting an admissible transition
function whose induced MDP has optimal value strictly below the threshold
at the initial state. The proof of Theorem~\ref{thm:sa-rmdp-oracle-polynomial}
shows that every negative instance has such a certificate of polynomial size.

\smallskip
\noindent\textbf{Connections with stochastic games.}
The oracle fixed-point theorem yields polynomial-time algorithms
for rational discounted turn-based games and simple stochastic
games~\cite{OpenAI2026LP}. For $s$-rectangular
RMDPs, Grand-Cl\'ement et al.~\cite{GrandClementEtAl2026}
give a concurrent game in which nature chooses an extreme point of
the uncertainty set. Our reduction works directly with the halfspaces,
and the converse reduction represents the minimizing player's mixed
moves by local polytopes. Asadi and
Chatterjee~\cite{AsadiChatterjee2026} prove
$\sPOSSLP$-hardness for concurrent reachability games in which every
play reaches a terminal within a polynomial number of steps. We use this
bound to fix the discount factor in advance. For the upper bound,
Meiburg's reduction~\cite{Meiburg2026} allows us to
combine polynomially many adaptive $\sPOSSLP$ queries into one.

\smallskip
\noindent\textbf{Non-rectangular uncertainty.}
Mannor et al.~\cite{MannorEtAl2016} augment the state space to handle
$k$-rectangular uncertainty over finite horizons. Goyal and
Grand-Cl\'ement~\cite{GoyalGrandClement2023} model dependencies across
states using independently chosen factors shared by several transitions.
Under static semantics, Li and Zhou~\cite{LiZhou2026}
express the robust value as the infimum of Bayes-optimal values over
priors on the fixed transition function. Wiesemann et
al.~\cite{WiesemannEtAl2013} show that remembering one observation can
improve the worst-case reward.
Madani et al.~\cite{MadaniEtAl2003} proved that it is
undecidable whether a policy in a partially observable MDP can achieve
an expected discounted reward strictly above a given threshold over an
infinite horizon. In our setting, the agent observes the current state
at every step. Only the transition function chosen before the run is
hidden.
Engelen et al.~\cite{EngelenEtAl2026} proved
$\forall\bR$-hardness of robust policy comparison under general
polytopic uncertainty. Their reduction compares a deterministic policy
with a policy that always earns zero. We adapt their construction for
evaluating polynomials to prove hardness for policy evaluation and
bounded-memory policy existence.

\section{Preliminaries}

We write $\bR$ and $\bR_{\geq 0}$ for the reals and the nonnegative reals,
respectively.  For a finite set $X$, its cardinality is $|X|$, and $\cD(X)$ is the
set of discrete probability distributions over $X$.  Vectors and matrices are
written in bold. For $\vec{x}\in\bR^J$, the element indexed by $j\in J$
is $\vec{x}(j)$. For integer tuples and tuples of polynomial variables,
we also write $x_j$ for $\vec{x}(j)$.
The infinity norm of a vector $\vec{x}$ is written $\norminf{\vec{x}} = \max_{j\in J} |\vec{x}(j)|$.
The vector $\vec{e}_s\in\bR^S$ denotes the standard
basis vector associated with $s\in S$.
A \emph{dyadic point} is a vector with elements of the form $\nicefrac{z}{2^m}$ with
$z\in\bZ$ and $m\in\bZ_{\geq 0}$. Each element has a finite
binary expansion~\cite{DBLP:journals/mp/AbdiCGT25}.

A convex polytope is a nonempty, closed, and bounded set $\{\vec{x}\in\bR^n \mid
      \vec{D}\vec{x}\leq \vec{b}\}$,
which we denote by the tuple $(\vec{D},\vec{b})$.  Its vertices are
denoted by $\vertices(\vec{D},\vec{b})$.  All numerical input in what
follows is rational and encoded in binary, unless stated otherwise.
We use the following standard bit-complexity fact about rational polytopes.
\begin{lemma}[Polynomial vertex encoding]
\label{lem:vertex-size}
Every vertex of a rational polytope
$(\vec{D},\vec{b})\subseteq\bR^n$ has encoding length polynomial in
the encoding length of $(\vec{D},\vec{b})$.  Given a rational point
$\vec{x}$, whether $\vec{x}$ is a vertex can be checked in
polynomial time.
\end{lemma}
\begin{proof}
At a vertex, the normals of the tight inequalities span $\bR^n$.  Hence one may
select $n$ linearly independent tight inequalities whose unique solution is the
vertex.  After clearing denominators, Cramer's rule and the standard determinant
bound give polynomially many bits for every element.  To verify a proposed
vertex, check all inequalities, collect the tight ones using exact rational
arithmetic, and compute the rank of their coefficient matrix.
\end{proof}

\subsection*{Complexity Theory}
We assume familiarity with $\sP$, $\sNP$,
$\sPSPACE$, and $\sEXPTIME$~\cite{DBLP:books/daglib/0072413,DBLP:books/daglib/0023084}.
We use deterministic logspace many-one reductions for $\sP$-hardness
and $\sP$-completeness, and computable many-one reductions for
co-r.e.-hardness and co-r.e.-completeness. All other reductions are
polynomial-time many-one reductions unless stated otherwise.

We use the first-order theory of the reals over
$(\bR,0,1,+,\cdot,\leq)$. For a quantifier-free formula $\phi$, consider
sentences of the forms
\[
  \exists\vec x\,\phi(\vec x),\qquad
  \forall\vec y\,\phi(\vec y),\qquad
  \exists\vec x\,\forall\vec y\,\phi(\vec x,\vec y).
\]
The classes $\exists\bR$, $\forall\bR$, and $\exists\forall\bR$
consist of the problems reducible in polynomial time to deciding truth
for the respective forms. Negation gives $\forall\bR=\mathsf{co}\exists\bR$,
and $\sNP\subseteq\exists\bR\subseteq\exists\forall\bR\subseteq\sPSPACE$
\cite{SchaeferStefankovic2025}.

\subsection{Markov decision processes}

\begin{definition}[MDP]
A Markov decision process (MDP) is a tuple $M=(S,A,P,R,\sinit,\gamma)$,
where $S$ and $A$ are nonempty finite sets of states and actions,
$P \colon S\times A\to\cD(S)$ is the transition function,
$R \colon S\times A\to\bR$ is the reward function, $\sinit \in S$ is the initial state,
and $\gamma\in(0,1)$ is the discount factor.
\end{definition}
Write $\vec p_{sa}\in\cD(S)$ for the transition row at $(s,a)$,
with $\vec p_{sa}(s')=P(s,a)(s')$.

\subsection*{Policies}
A \emph{policy} resolves the nondeterminism of an MDP. 
A \emph{randomized history-dependent} policy assigns an action distribution to the observed history
$h_t=(s_0,a_0,\ldots,s_{t-1},a_{t-1},s_t) \in (S \times A)^{t} \times S$, so that
$\pi_t \colon (S\times A)^t\times S\to\cD(A)$ for every timestep $t$. 
A \emph{memoryless randomized} policy maps each state to a distribution over actions,
$\pi \colon S\to\cD(A)$, and \emph{memoryless deterministic} policies map each state to an action $\pi \colon S\to A$. We denote these restricted policy classes by $\PiMR$ and $\PiMD$, respectively, and write $\Pi$ for the set of all (randomized history-dependent) policies. 

We also consider finite-memory policies. A policy is finite-memory if it can be implemented by a finite-state controller (FSC).
\begin{definition}[FSC]
\label{def:fsc}
A randomized finite-state controller (FSC) for state and action sets $S,A$ is a
tuple $\mathcal C=(Q,\alpha,\sigma,\tau)$,
where $Q$ is a nonempty finite set of memory states,
$\alpha\in\cD(Q)$ is the initial-memory distribution,
$\sigma \colon S\times Q\to\cD(A)$ is the action-selection rule, and $\tau \colon Q\times S\times A\times S\to\cD(Q)$ is the memory-update rule.
The size of $\mathcal C$ is $|Q|$. The controller is \emph{rational} if all
entries of $\alpha$, $\sigma$, and $\tau$ are rational.
\end{definition}
At time $t$, given $(s_t,q_t)$, the controller
samples $a_t$ according to $\sigma(s_t,q_t)$.
After observing $s_{t+1}$, it
samples $q_{t+1}$ according to
$\tau(q_t,s_t,a_t,s_{t+1})$. Given a reached state-action history,
all compatible memory paths have the same transition-likelihood factor.
It cancels on conditioning, so the FSC $\mathcal C$ induces the same
history-dependent policy $\pi_{\mathcal C}$ for all admissible transition functions.

\subsection*{Objective and Value}
For an MDP $M$ and a policy $\pi$, the value from state $s$ is
\[
    V_M^\pi(s)
    =\mathbb{E}^{\pi}_{P,s}\!\left[
        \sum_{t=0}^{\infty}\gamma^t R(s_t,a_t) \right].
\]
The subscript $s$ means that the run starts at $s$.  We identify value
functions with vectors indexed by $S$, and omit $M$ or $\pi$ when clear
from the context.
The optimal value
is $V_M^*=\sup_{\pi\in\Pi}V_M^\pi$.  
Memoryless deterministic policies suffice
for discounted reward in standard finite MDPs~\cite{Puterman1994}, and hence
\[
    V_M^*=\max_{\pi\in\PiMD}V_M^\pi.
\]

The Bellman operator of $M$ is
\begin{equation}\label{eq:mdp:bellman}
    \mathfrak{B}_M(V)(s)
    =\max_{a\in A}\left\{
       R(s,a)+\gamma\vec{p}_{sa}^{\T}V
     \right\}.
\end{equation}
It is a contraction in the $L_\infty$ norm, and its unique fixed point is
$V_M^*$.  Moreover, the value of an MDP and its comparison with a rational
threshold can be computed in polynomial time by solving the linear program
\begin{equation}
\begin{aligned}
    \text{minimize}\quad & \vec{c}^{\T}\vec{v} \\
    \text{subject to}\quad
      &(-\vec{e}_s+\gamma\vec{p}_{sa})^{\T}
        \vec{v}\leq -R(s,a)
        &&\text{for all }s\in S,\ a\in A,
\end{aligned}
\label{eq:mdp-lp}
\end{equation}
where $\vec{c}$ is the all-ones vector
\cite{Puterman1994}.
The unique optimal solution is $\vec v=V_M^*$.

\subsection{Robust Markov decision processes}
In an RMDP the transition rows are uncertain. We collect them in a
single \emph{transition vector} $\vec u$ indexed by triples $(s,a,s')$.
The elements with a common $(s,a)$ form a row, and all rows at $s$
form a block.

\begin{definition}[RMDP]
A robust Markov decision process (RMDP) is a tuple
$\cM=(S,A,\cU,R,\sinit,\gamma)$,
where $S,A,R,\sinit$, and $\gamma$ are as for MDPs, and
$\cU\subseteq\bR_{\geq 0}^{S\times A\times S}$ is a nonempty uncertainty set whose every
$\vec{u}\in\cU$ satisfies $
    \sum_{s'\in S}\vec{u}(s,a,s')=1$, for all $(s,a)\in S\times A$.
Each $\vec{u}\in\cU$ induces a transition function
$P_{\vec{u}}(s,a)(s')=\vec{u}(s,a,s')$ and therefore an ordinary
MDP $M(\vec u)=(S,A,P_{\vec u},R,\sinit,\gamma)$.
\end{definition}

The agent observes the states and its own actions. Nature chooses the
transition vector without revealing it to the agent. We compare static
semantics with two games in which nature may revise its choice.
The timing of each revision determines which rows nature must choose
together.

\begin{definition}[RMDP semantics]
\label{def:uncertainty-semantics}
Fix an RMDP $\cM$, a policy $\pi\in\Pi$, and a starting state $s\in S$.
Write $\pi(h_t)=\pi_t(h_t)$ for the action distribution after history $h_t$.
\begin{description}
\item[Static semantics.] Nature chooses one transition vector $\vec u\in\cU$
before the run and uses it at every step. The robust value is
\[
    V_{\cM,\mathrm{st}}^\pi(s)
    =\inf_{\vec u\in\cU} V_{M(\vec u)}^\pi(s).
\]
\item[Concurrent-game semantics.] At each history $h_t$, nature observes the
agent's action distribution $\pi(h_t)$ and chooses a transition vector
$\vec u_t=\nu_t(h_t,\pi(h_t))\in\cU$. The agent then draws
$a_t$ from $\pi(h_t)$.
\item[Dynamic (turn-based game) semantics.] At each history $h_t$, the agent
first draws $a_t$ from $\pi(h_t)$. Nature observes $a_t$ and chooses a transition
vector $\vec u_t=\nu_t(h_t,a_t)\in\cU$.
\end{description}
In both game semantics, the next state $s_{t+1}$ is drawn from
$P_{\vec u_t}(s_t,a_t)$. For $\zeta\in\{\mathrm{game},\mathrm{dyn}\}$,
let $\mathfrak N_\zeta$ be the set of nature policies $\nu=(\nu_t)_{t\geq0}$
with the information specified for $\zeta$. The robust value is
\[
    V_{\cM,\zeta}^\pi(s)
    =\inf_{\nu\in\mathfrak N_\zeta}
      \mathbb{E}^{\pi}_{\nu,s}\!\left[
        \sum_{t=0}^{\infty}\gamma^t R(s_t,a_t)\right].
\]
For $\zeta\in\{\mathrm{st},\mathrm{game},\mathrm{dyn}\}$, the optimal robust
value is $V_{\cM,\zeta}^*=\sup_{\pi\in\Pi}V_{\cM,\zeta}^\pi$.
We write $V_\cM^\pi$ and $V_\cM^*$ for the static values.
For an FSC $\mathcal C$, we write $V_\cM^{\mathcal C}=V_\cM^{\pi_{\mathcal C}}$.
\end{definition}

Concurrent nature can always reuse a single transition vector. At each
history, dynamic nature can ignore the realized action and choose the
transition vector that concurrent nature would choose against the
fixed policy's action distribution. Thus, componentwise,
\begin{equation}
    V_{\cM,\mathrm{dyn}}^\pi
      \leq V_{\cM,\mathrm{game}}^\pi
      \leq V_{\cM,\mathrm{st}}^\pi
    \quad\text{and}\quad
    V_{\cM,\mathrm{dyn}}^*
      \leq V_{\cM,\mathrm{game}}^*
      \leq V_{\cM,\mathrm{st}}^*.
\label{eq:dynamic-below-static}
\end{equation}

Figure~\ref{fig:ex:RMDP} shows two ways of coupling transition rows.
We write $\cU_s$ and $\cU_{(s,a)}$ for the projections of $\cU$ onto
the block at $s$ and the row at $(s,a)$, respectively.
For $\vec u_s\in\cU_s$ and $\vec u_{sa}\in\cU_{(s,a)}$, we retain the
original indices in $\vec u_s(s,a,s')$ and $\vec u_{sa}(s,a,s')$.
We write $\vec u_s(s)$ for the $A\times S$ matrix whose $(a,s')$ entry
is $\vec u_s(s,a,s')$.
A product of these projections concatenates the chosen blocks or rows into one
transition vector~\cite{SuilenPerez2026}.

\begin{definition}[Rectangularity]
The uncertainty set $\cU$ is \emph{$(s,a)$-rectangular} if its rows
can be chosen independently, and \emph{$s$-rectangular} if its blocks
can be chosen independently. The respective factorizations are
\[
  \cU=\bigtimes_{(s,a)\in S\times A}\cU_{(s,a)}
  \qquad\text{and}\qquad
  \cU=\bigtimes_{s\in S}\cU_s.
\]
Every $(s,a)$-rectangular set is $s$-rectangular. An $s$-rectangular
set is \emph{strictly $s$-rectangular} if some block $\cU_s$ is a
proper subset of $\bigtimes_{a\in A}\cU_{(s,a)}$.
A set is \emph{non-rectangular} if
$\cU\subsetneq\bigtimes_{s\in S}\cU_s$.
\end{definition}

\begin{proposition}[Sufficient policy classes~\cite{WiesemannEtAl2013}]
Under static semantics, an RMDP with convex polytopic uncertainty has a
memoryless deterministic optimal policy if it is $(s,a)$-rectangular,
and a memoryless randomized optimal policy if it is $s$-rectangular.
\end{proposition}
For general non-rectangular uncertainty, memoryless policies need not
suffice, and Corollary~\ref{cor:nonrect-infinite-memory} gives an example
with no optimal FSC.

Under $(s,a)$-rectangularity, static and dynamic values agree for every
$\pi\in\PiMR$~\cite[Section~3]{Iyengar2005}. By~\eqref{eq:dynamic-below-static},
the concurrent-game value agrees as well. Since a memoryless deterministic
policy attains the static optimum, all three optimal values coincide.

Under $s$-rectangularity, nature can still choose a worst-case block at
each state against a given action distribution. The issue is whether
one transition vector also bounds the return of \emph{every} policy.
Li and Shapiro~\cite[Corollary~5]{LiShapiro2025} prove a finite-horizon
equivalence between the static and game formulations. For discounted
reward, Grand-Cl\'ement et al.~\cite[Proposition~2.2]{GrandClementEtAl2026}
prove equality of the optimal values against stationary and
history-dependent adversaries. We give the argument for both evaluation
and optimization to identify the transition vectors used below.

\begin{lemma}[Static and concurrent-game values under $s$-rectangularity]
\label{lem:srect-static-game-equivalence}
Let $\cM$ be an RMDP with $\cU=\bigtimes_{s\in S}\cU_s$, where each
$\cU_s$ is nonempty and compact. For every $\pi\in\PiMR$ there is a
transition vector $\vec{u}^\pi\in\cU$ such that
\[
    V_{\cM,\mathrm{st}}^\pi=V_{\cM,\mathrm{game}}^\pi
    =V_{M(\vec{u}^\pi)}^\pi.
\]
If each $\cU_s$ is also convex, there is a transition vector $\vec{u}^*\in\cU$
such that
\[
    V_{\cM,\mathrm{st}}^*=V_{\cM,\mathrm{game}}^*=V_{M(\vec{u}^*)}^*.
\]
A memoryless randomized policy then attains both robust optima.
\end{lemma}

\begin{proof}
Fix $\pi\in\PiMR$ and define
\[
    T^\pi_{\mathrm{game}}(\vec v)(s)
      =\sum_{a\in A}\pi(s)(a)R(s,a)
       +\gamma\min_{\vec{u}_s\in\cU_s}
          \sum_{a\in A}\sum_{s'\in S}
             \pi(s)(a)\vec{u}_s(s,a,s')\vec v(s').
\]
This operator is a $\gamma$-contraction. Its $T$-fold iterate from zero
gives the $T$-step concurrent-game value by backward induction, since
nature chooses a block before the action is drawn. The discounted tail
tends to zero uniformly over nature's choices, so the fixed point is
$W=V_{\cM,\mathrm{game}}^\pi$. At $W$ the objective is continuous
in $\vec{u}_s$, so compactness gives a minimizer $\vec{u}_s^\pi$
in each state. By $s$-rectangularity these blocks form one admissible transition vector
$\vec{u}^\pi=(\vec{u}_s^\pi)_{s\in S}$. The policy-evaluation
operator of $M(\vec{u}^\pi)$ therefore fixes $W$. By uniqueness of
its fixed point and~\eqref{eq:dynamic-below-static},
\[
    V_{\cM,\mathrm{game}}^\pi
       \leq V_{\cM,\mathrm{st}}^\pi
       \leq V_{M(\vec{u}^\pi)}^\pi
       =V_{\cM,\mathrm{game}}^\pi.
\]

Now assume each $\cU_s$ is convex. Let $V$ be the unique fixed point of
\begin{equation}
    T_{\mathrm{game}}(\vec v)(s)
       =\max_{\vec{x}\in\cD(A)}
          \min_{\vec{u}_s\in\cU_s}
          \sum_{a\in A}\vec{x}(a)
          \left(R(s,a)+\gamma\sum_{s'\in S}
             \vec{u}_s(s,a,s')\vec v(s')\right).
\label{eq:srect-game-bellman}
\end{equation}
The same finite-horizon argument, now maximizing over action
distributions at each step, gives $V=V_{\cM,\mathrm{game}}^*$. Let
$\pi^*$ choose a maximizing distribution at $V$ in each state.
Then $T_{\mathrm{game}}^{\pi^*}$ fixes $V$, so $\pi^*$ attains $V$.
At each state, the objective in
\eqref{eq:srect-game-bellman} is continuous and affine in each argument.
Since $\cD(A)$ and $\cU_s$ are compact and convex, Sion's minimax
theorem~\cite{Sion1958} interchanges the maximum and minimum. For a fixed
block the maximum is attained at a pure action, so
\[
    V(s)=\min_{\vec{u}_s\in\cU_s}\max_{a\in A}
          \left(R(s,a)+\gamma\sum_{s'\in S}\vec{u}_s(s,a,s')V(s')\right).
\]
Choose a minimizing block $\vec{u}_s^*$ in each state. Their product
$\vec{u}^*\in\cU$ makes $V$ a fixed point of the optimality operator
of $M(\vec{u}^*)$. Thus the same transition vector gives the following bound
for every $\pi\in\Pi$.
\[
    V_{\cM,\mathrm{st}}^\pi\leq V_{M(\vec{u}^*)}^\pi
       \leq V_{M(\vec{u}^*)}^*=V.
\]
The fixed-policy equality gives $V_{\cM,\mathrm{st}}^{\pi^*}
=V_{\cM,\mathrm{game}}^{\pi^*}=V$, proving both optimality claims.
The two fixed-point equations are the discounted Bellman equations
of Wiesemann et al.~\cite[Theorems~3.2 and~4.1]{WiesemannEtAl2013}.
\end{proof}

\subsubsection*{Rectangular Hulls}
For any uncertainty set $\cU$, its two rectangular hulls are
\[
    \cU^s=\bigtimes_{s\in S}\cU_s,
    \qquad
    \cU^{sa}=\bigtimes_{(s,a)\in S\times A}\cU_{(s,a)}.
\]
Li and Shapiro~\cite[Theorem~4]{LiShapiro2025} use the state hull to
reformulate their finite-horizon game as a static problem. We compare
both timings of nature's move for discounted reward. To use the resulting
equivalences in reductions, we also need polynomial-size descriptions
of the local uncertainty sets.

\begin{theorem}[Semantic equivalences and rectangular hulls]
\label{thm:semantics-rectangular-hulls}
Let $\cM$ have a nonempty compact convex uncertainty set $\cU$.
Write $\cM^s$ and $\cM^{sa}$ for the RMDPs on $S$ obtained by replacing
$\cU$ with $\cU^s$ and $\cU^{sa}$, respectively. Each table entry gives
the RMDP whose \emph{static} value agrees at every state with the value
under the indicated semantics on $\cM$, both for each fixed $\pi\in\PiMR$
and for the optimum over $\Pi$.
\[
\begin{array}{lccc}
\toprule
\text{Uncertainty of }\cM & \text{Static} & \text{Concurrent-game} & \text{Dynamic}\\
\midrule
(s,a)\text{-rectangular} & \cM & \cM   & \cM\\
s\text{-rectangular}     & \cM & \cM   & \cM^{sa}\\
\text{Non-rectangular}   & \cM & \cM^s & \cM^{sa}\\
\bottomrule
\end{array}
\]
Given a rational halfspace description of $\cU$, we can construct in
polynomial time a rectangular RMDP for either hull with local halfspace
descriptions and copies of the original states. Each copy preserves the
static optimal value of its original state in the hull. It also preserves
the static value of each $\pi\in\PiMR$ when we lift $\pi$ by playing
the same action distribution on all copies of each state.
\end{theorem}

\begin{proof}
At a history ending in $s$, concurrent nature uses only the block at $s$,
and dynamic nature uses only the row at $(s,a)$ after observing $a$.
Every choice in the corresponding projection extends to a vector in $\cU$.
Since nature may choose a new extension at each history, the conditional
transition laws coincide with those on the respective hull. Thus for every $\pi\in\Pi$,
\[
 V_{\cM,\mathrm{game}}^\pi=V_{\cM^s,\mathrm{game}}^\pi,\qquad
 V_{\cM,\mathrm{dyn}}^\pi=V_{\cM^{sa},\mathrm{dyn}}^\pi.
\]
Taking suprema over $\Pi$ gives both identities for the optimal values.
For each fixed $\pi\in\PiMR$ and for the optimum, concurrent-game and
static values agree on $\cM^s$ by Lemma~\ref{lem:srect-static-game-equivalence},
and dynamic and static values agree on $\cM^{sa}$ by $(s,a)$-rectangularity~\cite{Iyengar2005}.
Whenever $\cU$ already has the indicated rectangularity, it equals its hull.

The hull factors are projections of the input polytope. To keep the
original inequalities, we use two marginals of a distribution over
successor copies. The marginal on states gives the required transition
row. The marginal on copy indices of one row records a full transition
vector witnessing membership in the projection.

Use state space $S\times J$, where
$J=S\times A\times S$. Choose any $i_0\in J$ and start at
$(\sinit,i_0)$. Put $m=|S||A|$. At each copy $(s,i)$, group
all actions in one factor for the state hull, or give each action its own
factor for the state-action hull. Within a factor, fix an action $a_0$ and let
$q_a(t,j)\geq0$ be the transition probability to $(t,j)$ under action $a$.
Define $\vec u_q(j)=m\sum_{t\in S}q_{a_0}(t,j)$ for every $j\in J$ and impose
\[
 \vec u_q\in\cU,\qquad
 \sum_{j\in J}q_a(t,j)=\vec u_q(s,a,t)
\]
with the equality for every action $a$ in the factor and every $t\in S$.
Substitution gives rational linear constraints of polynomial total size.
Conversely, setting $q_a(t,j)=\nicefrac{\vec u(s,a,t)\vec u(j)}{m}$ realizes any
$\vec u\in\cU$ because each row sums to one and $\sum_{j\in J}\vec u(j)=m$.
Thus the successor marginals of
each factor are exactly the required projection.

Copy the rewards as $R'((s,i),a)=R(s,a)$, keep $\gamma$, and lift any
fixed $\pi\in\PiMR$ by $\pi'((s,i))=\pi(s)$. For a continuation value
$\vec v'(t,j)=\vec v(t)$, the expected continuation under $q_a$ depends only on
its successor marginal. Hence the evaluation and optimality Bellman
operators lift those on the hull. By uniqueness of their fixed points,
the value at each copy $(s,i)$ equals the corresponding hull value at $s$.
\end{proof}

\subsection{Problem Statements and Encodings}
We take the stated rectangularity assumption as an input promise.
For $(s,a)$-rectangular and $s$-rectangular RMDPs, respectively, the input
gives rational halfspace descriptions of the local factors
\[
    \cU_{(s,a)}=(\vec{D}_{sa},\vec{b}_{sa}), \qquad \cU_{s} = (\vec{D}_s,\vec{b}_s).
\]
For non-rectangular RMDPs, the input gives a single rational halfspace
description $(\vec{D},\vec{b})$ of $\cU$. A global description alone
does not imply coupling across states, since it can also describe a product.
The descriptions include nonnegativity and row-sum constraints.  Their
coefficients, rewards, discount factor, and threshold are encoded in
binary, and vertices are not listed.
We denote the total encoding size of $\cM$ as $N(\cM)$.

We use static semantics by default. For evaluation of a fixed rational
memoryless policy and for unrestricted policy existence,
Theorem~\ref{thm:semantics-rectangular-hulls} transfers concurrent-game and
dynamic instances to the corresponding static instances. For finite-state
controllers we specify the semantics separately.
Our two decision problems concern the value at the initial state.
\begin{problem}[Robust policy evaluation]
\label{prob:evaluation}
Given an RMDP $\cM$, a threshold $\kappa\in\bQ$, and either a rational
memoryless randomized policy $\pi$ or a rational FSC $\mathcal C$, decide
whether $V_{\cM}^\pi(\sinit)\geq\kappa$ or
$V_{\cM}^{\mathcal C}(\sinit)\geq\kappa$, respectively.
\end{problem}
\begin{problem}[Robust policy existence]
\label{prob:threshold}
Given an RMDP $\cM$ and a threshold $\kappa\in\bQ$, decide whether some
$\pi\in\Pi$ satisfies $V_{\cM}^\pi(\sinit)\geq\kappa$, or equivalently,
whether $V_{\cM}^*(\sinit)\geq\kappa$.
\end{problem}
Problem~\ref{prob:threshold} allows arbitrary real action probabilities
and unbounded memory.
The equivalence in Problem~\ref{prob:threshold} holds also at equality.
Indeed, the space of policies is a compact product of action simplexes indexed by
finite histories. The $T$-step return is a polynomial in finitely many entries of
the policy and transition vector, hence continuous.
Its error is bounded uniformly by
$\nicefrac{\gamma^T\max_{s,a}|R(s,a)|}{(1-\gamma)}$, so the infinite-horizon return is
jointly continuous. Its minimum over the compact uncertainty set is
continuous in the policy and attains a maximum on the policy space.

\section{Complexity of \texorpdfstring{$(s,a)$}{(s,a)}-Rectangular RMDPs}
\label{sec:bellman-fixed-points}
When nature chooses each transition row independently, one linear
program per state-action pair suffices to evaluate the robust Bellman
operator. Direct iteration can take exponentially many steps when the
discount factor is close to one. We use an oracle theorem to approximate
the fixed point and a denominator bound to recover it exactly. We first
derive the bound for ordinary MDPs, then extend it to the rows that
attain nature's minima in an RMDP.

\subsection{Oracle Fixed Points and Discounted MDPs} 
A dyadic evaluation oracle for a map
$f \colon [-1,1]^n\to[-1,1]^n$ takes a dyadic point $\vec{x}$ and a nonnegative
integer precision $m$, and returns a dyadic vector $\vec{y}\in[-1,1]^n$
with $m$ bits after the binary point in each element and
$\|\vec{y}-f(\vec{x})\|_\infty\leq2^{-m}$.

\begin{theorem}[Oracle fixed-point approximation~{\cite[Theorem~8, Section~8]{OpenAI2026LP}}]
\label{thm:oracle-contraction}
Let $b,k \in \bZ_{\geq 0}$ be nonnegative integers, and let
$f\colon [-1,1]^n\to[-1,1]^n$ satisfy
\[
    \|f(\vec{x})-f(\vec{y})\|_\infty
      \leq(1-2^{-b})\|\vec{x}-\vec{y}\|_\infty.
\]
Given an evaluation oracle for $f$, a deterministic algorithm returns a
dyadic point within $2^{-k}$ of its unique fixed point in the $L_\infty$
norm.  With $n,b,k$ encoded in unary, its bit complexity is polynomial in
$n+b+k$, including all query and answer bits, apart from the cost of
the oracle evaluations.
\end{theorem}

For a $\gamma$-contraction, we may take
$b=\lceil-\log_2(1-\gamma)\rceil$. For example, if
$\gamma=1-2^{-q}$ with $q\in\bZ_{\geq1}$, then $b=q$.
The time bound is polynomial in $q$ even though $\nicefrac{1}{(1-\gamma)}=2^q$.

Next, define the rounding function
\[
    \rho_m(t)=2^{-m}\lfloor2^m t\rfloor
       \qquad\text{for }t\in[-1,1].
\]
Then $\rho_m(t)\in[-1,1]$ is dyadic with $m$ binary places and
$0\leq t-\rho_m(t)<2^{-m}$.  
We apply $\rho_m$ elementwise to vectors.

To recover exact values from an approximation, we use a bound on their denominators.
\begin{lemma}[Exact recovery from approximation]
\label{lem:fixed-point-rational-recovery}
Assume the prerequisites of Theorem~\ref{thm:oracle-contraction} hold.
Let $\vec{w}$ be the fixed point of $f$.
Suppose $C\geq1$ is rational and every element of
$C\vec{w}$ is rational with reduced denominator at most $2^B$, for a known
nonnegative integer $B$.  Then $C\vec{w}$ can be recovered exactly in time polynomial in $n,b,B$ and the encoding length of $C$, apart from the cost
of the oracle evaluations.
\end{lemma}
\begin{proof}
Set $k=2B+\lceil\log_2 C\rceil+3$.
By \Cref{thm:oracle-contraction}, we obtain a dyadic vector $\vec{x}$ such that
\[
    \|C\vec{x}-C\vec{w}\|_\infty
       \leq C2^{-k}\leq2^{-2B-3}.
\]
Two distinct reduced fractions with denominators at most $2^B$ differ by at least $2^{-2B}$.  
Hence each element of $C\vec{w}$ is a fraction within $2^{-2B-3}$ of the corresponding element of $C\vec{x}$.
It can be found in polynomial time by continued-fraction rational
reconstruction~\cite{DBLP:books/daglib/0090562,DBLP:journals/toms/CookS11}.  
The error is smaller than $\nicefrac{1}{(2q^2)}$ for its
denominator $q$, so the desired fraction occurs among the convergents of
the approximation.  Their computation and the uniqueness test use
polynomially many bit operations.  The numerators also have polynomial encoding length because $\|C\vec{w}\|_\infty\leq C$.
\end{proof}

For a rational discounted MDP $M$ with Bellman operator
$\mathfrak{B}_M$, define
\begin{equation}\label{eq:MDP:oracle:constants}
    R_{\max}=\max_{s\in S,\,a\in A}|R(s,a)|,
    \qquad
    C=\max\left\{1,\frac{R_{\max}}{1-\gamma}\right\},
    \qquad
    f_M(\vec{x})=\frac{1}{C}\mathfrak{B}_M(C\vec{x}).
\end{equation}
The scale $C$ bounds the discounted values and makes $f_M$ a self-map on $[-1,1]^S$.  Taking the maximum with $1$ also covers zero rewards.
We now construct the dyadic evaluation oracle for MDPs.

\begin{lemma}[Evaluation oracle for MDPs]
\label{lem:mdp-evaluation-oracle}
Let $N(M)$ be the encoding length of $M$.  The map $f_M$ is a self-map of
$[-1,1]^S$ with an evaluation oracle
\[
    \mathcal{O}_M(\vec{x},m)(s)
       =\rho_m\!\left(\max_{a\in A}
           \left\{\frac{R(s,a)}{C}
                        +\gamma\vec{p}_{sa}^{\T}\vec{x}\right\}\right).
\]
For every dyadic $\vec{x}\in[-1,1]^S$ and nonnegative integer $m$, this
oracle returns a dyadic vector in $[-1,1]^S$ within $2^{-m}$ of
$f_M(\vec{x})$ in time polynomial in $N(M)$, the encoding length of
$\vec{x}$, and $m$.
\end{lemma}
\begin{proof}
The rational number $C$ has encoding length polynomial in $N(M)$.
For every query point $\vec{x}$, each normalized action expression has
absolute value at most $\nicefrac{R_{\max}}{C}+\gamma\leq1$.  Their elementwise
maxima therefore lie in $[-1,1]^S$ and equal $f_M(\vec{x})$.
There are $|S||A|$ such expressions, each involving a sum of $|S|$
rational terms.  Exact rational arithmetic computes all their values
and maxima in polynomial time, with intermediate encoding lengths
polynomial in $N(M)$ and the query length. 
Applying $\rho_m$ uses integer division on numbers with polynomially many bits in these parameters and
$m$.  
The range and error bounds follow from the definition of $\rho_m$.
\end{proof}

\paragraph*{A denominator bound for discounted values.}
Let $\vec{P}$ be a rational $n\times n$ stochastic matrix,
$\vec{r}\in\bQ^n$, and $\gamma\in\bQ\cap(0,1)$. Let $L$ bound the total
binary encoding length of the entries of $\vec{P},\vec{r}$ and of $\gamma$.
Since $\vec{P}$ is stochastic, the induced matrix norm satisfies
$\norminf{\gamma\vec{P}}=\gamma<1$. Thus $\vec{I}-\gamma\vec{P}$ is
invertible and the system $(\vec{I}-\gamma\vec{P})\vec{v}=\vec{r}$ has
a unique solution. Writing
$\operatorname{den}(\vec v(i))$ for the reduced denominator of its $i$-th element, we have
\begin{equation}
    \operatorname{den}(\vec v(i))\leq 2^{n(L+1)} \qquad (1\leq i\leq n).
\label{eq:discounted-denominator-bound}
\end{equation}
Let $D$ be the product of the denominators of all the input entries,
including $\gamma$. 
Then $D\leq 2^L$, and both
$\vec{H}=D(\vec{I}-\gamma\vec{P})$ and $D\vec{r}$ are integral.
Each row of $\vec{H}$ has Euclidean norm at most $D(1+\gamma)\leq 2D$, since a probability row has Euclidean norm at most one. By Cramer's rule, $\operatorname{den}(\vec v(i))$ divides $|\det\vec{H}|$, which is at most
$(2D)^n$ by Hadamard's inequality.

\begin{theorem}[Discounted MDPs via the oracle theorem]
\label{thm:mdp-oracle-polynomial}
Using \Cref{thm:oracle-contraction}, the exact optimal value vector and an
optimal memoryless deterministic policy of a rational discounted MDP can
be computed in polynomial time. 
\end{theorem}
\begin{proof}
Let $N(M)$ be the encoding length of $M$.  By
\Cref{lem:mdp-evaluation-oracle}, $f_M$ maps $[-1,1]^S$ to itself and has a
polynomial-time evaluation oracle.  Since every transition row is a
probability distribution,
\[
    \|f_M(\vec{x})-f_M(\vec{y})\|_\infty
       \leq\gamma\|\vec{x}-\vec{y}\|_\infty.
\]
Its unique fixed point is $\vec{w}=\nicefrac{V_M^*}{C}$.  Choose
$b=\lceil-\log_2(1-\gamma)\rceil$, so that
$\gamma\leq1-2^{-b}$.  Both $b$ and the encoding length of $C$ are
polynomially bounded in $N(M)$.

It remains to bound the denominators of $V_M^*$.  For any
$\pi\in\PiMD$, let $\vec{P}_\pi$ and $\vec{r}_\pi$ be its transition
matrix and reward vector.  Its value is the unique solution of
\[
    (\vec{I}-\gamma\vec{P}_\pi)V_M^\pi=\vec{r}_\pi.
\]
The entries of $\vec{P}_\pi$ and $\vec{r}_\pi$ are selected from the input.
Hence~\eqref{eq:discounted-denominator-bound} with $n=|S|$ and $L=N(M)$
bounds the reduced denominators uniformly over $\pi$.
An optimal memoryless deterministic policy exists, so this bound also
applies to $V_M^*$.  We recover $V_M^*$ by
\Cref{lem:fixed-point-rational-recovery}.  Its query count, query lengths,
and requested precisions are polynomial in $N(M)$, so
\Cref{lem:mdp-evaluation-oracle} makes the complete computation
polynomial-time.  Selecting an action attaining
$\mathfrak{B}_M(V_M^*)(s)$ at every state gives an optimal policy.  Finally, comparison
with a rational threshold uses exact rational arithmetic.
\end{proof}

\subsection{Discounted \texorpdfstring{$(s,a)$}{(s,a)}-Rectangular RMDPs}
For an ordinary MDP, the rows witnessing the denominator bound occur
in the input. For an RMDP we must also bound the encoding length of the
rows that nature chooses.
Let $\cM=(S,A,\cU,R,\sinit,\gamma)$ with
$\cU=\bigtimes_{(s,a)\in S\times A}\cU_{(s,a)}$, where every
$\cU_{(s,a)}=(\vec{D}_{sa},\vec{b}_{sa})$ is a nonempty rational convex
polytope.  For $\vec{u}_{sa}\in\cU_{(s,a)}$, write
$\vec{p}_{\vec{u}_{sa}}\in\cD(S)$ for the successor distribution
defined by $\vec{p}_{\vec{u}_{sa}}(s')=\vec{u}_{sa}(s,a,s')$.
The \emph{robust Bellman operator} is
\begin{equation}
    \mathfrak{B}_{\cM}(V)(s)
      =\max_{a\in A}\left\{
          R(s,a)+\gamma\min_{\vec{u}_{sa}\in\cU_{(s,a)}}
             \bigl(\vec{p}_{\vec{u}_{sa}}\bigr)^{\T}V
        \right\}.
\label{eq:rectangular-robust-bellman}
\end{equation}
All minima are attained by compactness.  The independence of the local
uncertainty sets allows nature to realize the minimizing rows
simultaneously in one admissible transition vector.

The robust Bellman characterization of Iyengar~\cite[Section~3]{Iyengar2005}
and Theorem~\ref{thm:semantics-rectangular-hulls} give the following lemma.
\begin{lemma}[Robust Bellman fixed point]
\label{lem:rectangular-bellman-fixed-point}
The operator $\mathfrak{B}_{\cM}$ is a $\gamma$-contraction in the $L_\infty$ norm.
Its unique fixed point is
$V_{\cM}^* = V_{\cM,\mathrm{st}}^*=V_{\cM,\mathrm{game}}^*=V_{\cM,\mathrm{dyn}}^*$.
A memoryless deterministic policy is optimal under all three semantics.
\end{lemma}

For $\cM$, define $R_{\max}$ and $C$ the same way
as for MDPs in Equation~\eqref{eq:MDP:oracle:constants}, and set
\[
    f_{\cM}(\vec{x})=\frac{1}{C}\mathfrak{B}_{\cM}(C\vec{x}).
\]

Just as for MDPs, we can construct a dyadic evaluation oracle for RMDPs.
\begin{lemma}[Evaluation oracle for RMDPs]
\label{lem:rmdp-evaluation-oracle}
Let $\cM$ be a $(s,a)$-rectangular RMDP, and let $N(\cM)$ be its encoding length, including the uncertainty sets' halfspace descriptions.  
The map $f_{\cM}$ is a
self-map of $[-1,1]^S$ with an evaluation oracle computable in time
polynomial in $N(\cM)$, the encoding length of a dyadic point
$\vec{x}$, and the requested precision $m$.
\end{lemma}
\begin{proof}
For each $(s,a)$, compute the exact optimal value $\ell_{sa}(\vec{x})$
of the rational linear program
\begin{equation}
\begin{aligned}
    \text{minimize}\quad &
       \bigl(\vec{p}_{\vec{u}_{sa}}\bigr)^{\T}\vec{x}\\
    \text{subject to}\quad &
       \vec{D}_{sa}\vec{u}_{sa}\leq\vec{b}_{sa}.
\end{aligned}
\label{eq:rmdp-oracle-lp}
\end{equation}
This program is feasible and bounded because the local uncertainty
polytope is nonempty and compact.  Its encoding length is polynomial in
$N(\cM)$ and the query length.  Classical polynomial-time linear
programming computes its rational optimum with
polynomial encoding length~\cite{Khachiyan1979}.

Using the above LP, the oracle returns the dyadic vector given by
\[
    \mathcal{O}_{\cM}(\vec{x},m)(s)
       =\rho_m\!\left(\max_{a\in A}
           \left\{\frac{R(s,a)}{C}
                        +\gamma\ell_{sa}(\vec{x})\right\}\right).
\]
Since $C>0$, the expression before rounding equals
$f_{\cM}(\vec{x})(s)$.  Every feasible row is a probability distribution,
so $|\ell_{sa}(\vec{x})|\leq1$.  Hence this expression has absolute value
at most $\nicefrac{R_{\max}}{C}+\gamma\leq1$.  Applying $\rho_m$ therefore gives a
dyadic vector in $[-1,1]^S$ with error less than $2^{-m}$ in the
$L_\infty$ norm.  
The construction solves $|S||A|$ linear programs and
performs polynomially many rational arithmetic operations and
comparisons, followed by rounding.  Its total bit complexity is
polynomial in $N(\cM)$, the query length, and $m$.
The oracle uses only the halfspace descriptions of the local polytopes.
\end{proof}

The linear programs also give a denominator bound, since each minimum
is attained at a vertex.
\begin{theorem}[Exact optimization under $(s,a)$-rectangularity]
\label{thm:sa-rmdp-oracle-polynomial}
For rational discounted
$(s,a)$-rectangular RMDPs, one can compute in deterministic polynomial time the exact
optimal robust value vector $V_\cM^*$, an optimal memoryless deterministic policy,
and a worst-case static transition vector $\vec{u}^*\in\cU$ with
$V^*_{M(\vec{u}^*)}=V_\cM^*$.
The robust policy existence problem for these RMDPs is $\sP$-complete
under deterministic logspace many-one reductions.
\end{theorem}
\begin{proof}
Choose
$b=\lceil-\log_2(1-\gamma)\rceil$ as for MDPs.  By
\Cref{lem:rmdp-evaluation-oracle}, $f_{\cM}$ maps $[-1,1]^S$ to itself
and has a polynomial-time evaluation oracle.  By
\Cref{lem:rectangular-bellman-fixed-point}, it is a
$\gamma$-contraction, and its fixed point is $\nicefrac{V_{\cM}^*}{C}$.

We first bound the denominators of the unknown value $V=V_\cM^*$.
At each state $s$, some action $a_s$ attains the maximum in
\eqref{eq:rectangular-robust-bellman} at $V$. For that action, the linear
minimum is attained at a vertex of $\cU_{(s,a_s)}$. Let $\vec{P}$ have
these vertex rows and put $\vec{r}(s)=R(s,a_s)$. Then $\vec{P}$ is
stochastic and the Bellman equality gives
\[
    (\vec{I}-\gamma\vec{P})V=\vec{r}.
\]
Summing the vertex encoding bounds of \Cref{lem:vertex-size} over the
input polytopes and adding the encoding lengths of $R$ and $\gamma$
gives a polynomial bound $L$ on the total encoding length of
$\vec{P},\vec{r},\gamma$, independent of the witnessing actions and rows.
By~\eqref{eq:discounted-denominator-bound} we may take $B=|S|(L+1)$ in
\Cref{lem:fixed-point-rational-recovery}. With the evaluation oracle of
\Cref{lem:rmdp-evaluation-oracle}, we recover $V$ exactly in polynomial
time.

With $V$ now known, solve~\eqref{eq:rmdp-oracle-lp} at $V$ for
\emph{every} $(s,a)$ and take any rational minimizer $\vec{u}_{sa}^*$
returned by the polynomial-time LP algorithm. Only the denominator bound
required vertex minimizers.
For an optimal policy, choose a maximizing action
$\pi^*(s)$ in~\eqref{eq:rectangular-robust-bellman} at each state.
Rectangularity combines all the minimizing rows, including those for
actions outside $\pi^*$, into one transition vector $\vec{u}^*\in\cU$.
Thus the ordinary Bellman operator of
$M(\vec{u}^*)$ fixes $V$, giving
\[
    V_{M(\vec{u}^*)}^\pi\leq V_{M(\vec{u}^*)}^*=V
    \qquad\text{for every }\pi\in\Pi.
\]
For the selected action $a=\pi^*(s)$, every admissible successor row
$\vec{p}$ satisfies $R(s,a)+\gamma\vec{p}^{\T}V\geq V(s)$. Iterating this
inequality under dynamic semantics and letting the discounted terminal
term tend to zero shows that $\pi^*$ guarantees $V$. By
\eqref{eq:dynamic-below-static}, it is optimal under all three semantics.
Comparing $V(\sinit)$ with the rational threshold establishes membership in $\sP$.
For hardness, the logspace reduction from \textsc{Monotone Circuit Value}
in the proof of Theorem~\ref{thm:srect-policy-evaluation-complete} constructs
an $(s,a)$-rectangular RMDP with a single action. Its unique policy is
optimal, so omitting the policy table from the output gives a logspace
reduction to robust policy existence.
\end{proof}

\subsection{Corollary on the Complexity of Discounted Bisimulation Metrics}
We use the reduction of Suilen and P\'{e}rez~\cite{SuilenPerez2026} to
compute discounted bisimulation metrics between MDP states in polynomial
time. We then prove a matching lower bound for the threshold problem.

Fix a rational finite MDP $M=(S,A,P,R,\sinit,\gamma)$. For
$\mu,\nu\in\cD(S)$, let $\Gamma(\mu,\nu)$ be the set of \emph{couplings} between $\mu$ and $\nu$, i.e., nonnegative matrices
$\vec{\lambda}$ with row sums $\mu$ and column sums $\nu$.
For a pseudometric $d\colon S\times S\to\bR_{\geq 0}$, the Kantorovich
distance between $\mu$ and $\nu$ is
\[
    K_d(\mu,\nu)=\min_{\vec{\lambda}\in\Gamma(\mu,\nu)}
       \sum_{x,y\in S}\vec{\lambda}(x,y)d(x,y).
\]
Following~\cite{DBLP:conf/uai/FernsPP04,SuilenPerez2026},
define the operator $\mathfrak{F}$ on pseudometrics by
\[
    \mathfrak{F}(d)(s,t)=\max_{a\in A}\left\{
       (1-\gamma)|R(s,a)-R(t,a)|
       +\gamma K_d\bigl(P(s,a),P(t,a)\bigr)\right\}.
\]
The $(1-\gamma,\gamma)$-fixed-point bisimulation metric $d_\gamma^*$ is
the least solution of $d=\mathfrak{F}(d)$ in the pointwise order.
Every coupling has total mass one, so $\mathfrak{F}$ is monotone and is a
$\gamma$-contraction in the infinity norm. Hence its fixed point is unique,
and iteration from the zero pseudometric gives
\[
    d_\gamma^*(s,t)=\sup_{i\geq 0}\mathfrak{F}^{i}(\vec{0})(s,t)
    \qquad (s,t\in S).
\]

\begin{corollary}
\label{cor:bisimulation}
The $(1-\gamma,\gamma)$-fixed-point bisimulation metric $d_\gamma^*$ of a
rational finite MDP can be computed in polynomial time. Given such an MDP, two states $s,t$, and
a rational threshold $\kappa$, deciding whether $d_\gamma^*(s,t)\geq\kappa$
is $\sP$-complete under deterministic logspace many-one reductions.
\end{corollary}
\begin{proof}
In the $(s,a)$-rectangular RMDP $\cM$ of~\cite{SuilenPerez2026},
the state space is $S\times S$, the discount is $\gamma$, and action $a$
at $(s,t)$ has reward $(1-\gamma)|R(s,a)-R(t,a)|$ and uncertainty set
$\cU_{((s,t),a)}=\Gamma(P(s,a),P(t,a))$. Its robust Bellman operator
therefore agrees with $\mathfrak{F}$ on pseudometrics, giving
$V_\cM^*(s,t)=d_\gamma^*(s,t)$ for all $s,t\in S$.
The product coupling witnesses nonemptiness. Each coupling polytope has
$|S|^2$ variables, and writing each marginal equality as two inequalities
gives a rational halfspace description of polynomial total encoding length.
Thus \Cref{thm:sa-rmdp-oracle-polynomial} gives the exact metric in
polynomial time, and comparison with $\kappa$ places the threshold problem in $\sP$.

For hardness, we reduce from the fan-in-two \textsc{Monotone Circuit Value}
problem~\cite{Goldschlager1977}. Given a circuit with prescribed input
values and output gate $o$, construct an MDP with a state $s_g$ for each
gate $g$, an absorbing state $z$ of reward zero, two actions, and
$\gamma=\nicefrac{1}{2}$. The initial state is $s_o$. Input states are
absorbing and pay their Boolean value under both actions. Each internal
gate pays one under both actions. At an OR gate the two actions lead
deterministically to the respective predecessors. At an AND gate both
actions choose a predecessor uniformly at random.

Write $d_g=d_\gamma^*(s_g,z)$. Since $z$ is absorbing, the only coupling
of a successor distribution $\mu$ with the point mass at $z$ assigns
mass $\mu(t)$ to each pair $(t,z)$. Thus for either action $a$,
\[
    K_{d_\gamma^*}\bigl(P(s_g,a),P(z,a)\bigr)
       =\sum_{t\in S}P(s_g,a)(t)\,d_\gamma^*(t,z).
\]
For an input gate of value $b$, the fixed-point equation gives
$d_g=\nicefrac{(b+d_g)}{2}$, so $d_g=b$.
For an internal gate $g$ with predecessors $g_1,g_2$, it gives
\[
    d_g=
    \begin{cases}
        \frac12+\frac12\max\{d_{g_1},d_{g_2}\}
          & \text{if $g$ is an OR gate},\\[2mm]
        \frac12+\frac14(d_{g_1}+d_{g_2})
          & \text{if $g$ is an AND gate}.
    \end{cases}
\]
By induction over the circuit, $0\leq d_g\leq1$ for every gate.
An OR gate attains one exactly when at least one predecessor does,
and an AND gate attains one exactly when both do. Hence
$d_\gamma^*(s_o,z)\geq1$ if and only if the circuit evaluates to true.
A deterministic logspace transducer can output the MDP one gate at a
time, together with the pair $(s_o,z)$ and the threshold $1$.
\end{proof}

\section{Complexity of \texorpdfstring{$s$}{s}-Rectangular RMDPs}
In the concurrent game, nature chooses one transition block against
the agent's entire action distribution. Under $s$-rectangularity the
resulting value agrees with the static value for each memoryless
randomized policy and for optimal play
(Lemma~\ref{lem:srect-static-game-equivalence}). Under dynamic semantics,
Theorem~\ref{thm:semantics-rectangular-hulls} gives the $(s,a)$-rectangular case.

Evaluating a given rational memoryless randomized policy is $\sP$-complete.
Optimizing over action distributions can yield irrational values even
in a three-state RMDP. We relate the exact threshold problem to its
counterpart for discounted concurrent stochastic games and prove that
both problems are $\sPOSSLP$-complete.

\subsection{Policy Evaluation for \texorpdfstring{$s$}{s}-Rectangular RMDPs}

For a fixed action distribution, the expected continuation value is
linear in the entire transition block at a state. This lets us extend
the robust linear program of Suilen and P\'erez~\cite[Section~4.1]{SuilenPerez2026}
to $s$-rectangular uncertainty.

\begin{lemma}[Rational policy evaluation under $s$-rectangularity]
\label{lem:srect-policy-evaluation}
Given an $s$-rectangular RMDP $\cM$ with rational local polytopes in
halfspace representation and a rational policy $\pi\in\PiMR$, we can
compute $V_\cM^\pi$ exactly and compare $V_\cM^\pi(\sinit)$ with a
rational threshold $\kappa$ in polynomial time.
\end{lemma}

\begin{proof}
For every $s\in S$, set $R^\pi(s)=\sum_{a\in A}\pi(s)(a)R(s,a)$.
With $\cU_s=(\vec D_s,\vec b_s)$, the evaluation operator from
Lemma~\ref{lem:srect-static-game-equivalence} is
\begin{equation}
    T^\pi_{\mathrm{game}}(\vec v)(s)
      =R^\pi(s)+\gamma\min_{\vec{u}_s\in\cU_s}
         \pi(s)^{\T}\vec u_s(s)\vec v.
\label{eq:srect-policy-bellman}
\end{equation}
Its unique fixed point is $V_\cM^\pi$. To find it, maximize the sum
of the elements of a vector $\vec v$ subject to
$\vec v\leq T^\pi_{\mathrm{game}}(\vec v)$. Writing $\vec c$ for the
all-ones vector, we obtain
\begin{equation}
\begin{aligned}
    \text{maximize}\quad & \vec{c}^{\T}\vec{v} \\
    \text{subject to}\quad
      &\bigl(\vec{e}_s^{\T}
          -\gamma\pi(s)^{\T}\vec{u}_s(s)\bigr)
          \vec{v}
          \leq R^\pi(s)
      &&\text{for all }s\in S,\ \vec{u}_s\in\cU_s.
\end{aligned}
\label{eq:srect-robust-lp}
\end{equation}
The vector $V_\cM^\pi$ is feasible by
Equation~\eqref{eq:srect-policy-bellman}.  Conversely, every feasible
$\vec{v}$ satisfies the following inequalities by monotonicity,
and the iterates converge by contraction.
\[
    \vec{v}
       \leq T^\pi_{\mathrm{game}}(\vec{v})
       \leq (T^\pi_{\mathrm{game}})^2(\vec{v})
       \leq\cdots\longrightarrow V_\cM^\pi.
\]
Thus $V_\cM^\pi$ is the greatest feasible vector and, since
$\vec{c}$ is strictly positive, the unique optimal solution of
Program~\eqref{eq:srect-robust-lp}.

It remains to replace the infinitely many constraints by a polynomial number of
linear constraints.  Vectorize each $\vec{u}_s$ over $A\times S$ and
define the linear map
$\vec{Q}_s^\pi:\bR^S\to\bR^{A\times S}$ by
\[
    \bigl(\vec{Q}_s^\pi\vec{v}\bigr)(a,s')
       =\pi(s)(a)\vec{v}(s').
\]
Because $\pi$ is fixed, $\vec{Q}_s^\pi$ is a fixed rational matrix.  The
robust constraint associated with $s$ can be rewritten as
\begin{equation}
    \vec{e}_s^{\T}\vec{v}
      +\max_{\vec{D}_s\vec{u}_s
                    \leq\vec{b}_s}
        \left\{-\gamma
          \bigl(\vec{Q}_s^\pi\vec{v}\bigr)^{\T}
          \vec{u}_s\right\}
      \leq R^\pi(s).
\label{eq:srect-inner-lp}
\end{equation}
The inner LP is feasible and bounded because $\cU_s$ is a nonempty polytope.
The inequalities already include nonnegativity, so we treat the entries
of $\vec u_s$ as unrestricted variables when taking the dual.
By strong LP duality, its maximum equals the minimum of
$\vec{b}_s^{\T}\vec{w}_s$ over $\vec{w}_s\geq0$ with
$\vec{D}_s^{\T}\vec{w}_s
 =-\gamma\vec{Q}_s^\pi\vec{v}$~\cite{GORISSEN2015124}.

Consequently, Program~\eqref{eq:srect-robust-lp} is equivalent to the standard
LP
\begin{equation}
\begin{aligned}
    \text{maximize}\quad &\vec{c}^{\T}\vec{v} \\
    \text{subject to}\quad
      &\vec{e}_s^{\T}\vec{v}
         +\vec{b}_s^{\T}\vec{w}_s
         \leq R^\pi(s)
      &&\text{for all }s\in S,\\
      &\vec{D}_s^{\T}\vec{w}_s
         =-\gamma\vec{Q}_s^\pi\vec{v}
      &&\text{for all }s\in S,\\
      &\vec{w}_s\geq0
      &&\text{for all }s\in S.
\end{aligned}
\label{eq:srect-policy-eval-lp}
\end{equation}
If $\vec{D}_s$ has $m_s$ rows, this LP has
$|S|+\sum_{s\in S}m_s$ variables and a polynomial number of constraints.  All
coefficients have polynomial rational encoding length, since $\pi$ is part of
the input and is rational.  The $\vec{v}$-component of every optimum
is $V_\cM^\pi$.
Comparing its element at $\sinit$ with $\kappa$ proves
the claim under static semantics.  Lemma~\ref{lem:srect-static-game-equivalence}
gives the same value under concurrent-game semantics.
\end{proof}

\begin{theorem}[$\sP$-completeness of robust rational policy evaluation under
$s$-rectangularity]
\label{thm:srect-policy-evaluation-complete}
The fixed rational MR-policy evaluation problem of
Lemma~\ref{lem:srect-policy-evaluation} is $\sP$-complete under
deterministic logspace many-one reductions. Hardness already holds for
$(s,a)$-rectangular RMDPs with a single action and $\gamma=\nicefrac{1}{2}$.
\end{theorem}

\begin{proof}
Membership is Lemma~\ref{lem:srect-policy-evaluation}.  For hardness, reduce
from the fan-in-two \textsc{Monotone Circuit Value} problem, which is
$\sP$-complete under deterministic logspace many-one reductions~\cite{Goldschlager1977}.  Let $C$ be a monotone Boolean circuit with prescribed
input values, AND and OR gates, a designated output gate $o$, and $N$ gates in
total.

For a state $q$, let $\vec{\delta}_q$ denote the Dirac distribution at $q$.
Construct an RMDP with one state $s_g$ for every gate $g$, initial state
$s_o$, and one action $a$.  The unique policy satisfies $\pi(s_g)(a)=1$
for every gate $g$.  Set $\gamma=\nicefrac{1}{2}$.  If $g$ is a true input
gate, give $s_g$ reward $\nicefrac{1}{2}$ and a deterministic self-loop.
If $g$ is a false input gate, give it
reward zero and the same self-loop.  These states consequently have values one
and zero, respectively.  Every internal-gate state has reward zero.

For an AND gate $g$ with predecessors $g_1,g_2$, set $
  \cU_{s_g}
    =\operatorname{conv}\{
        \vec{\delta}_{s_{g_1}},
        \vec{\delta}_{s_{g_2}}\}$.
For an OR gate with the same predecessors, let $\cU_{s_g}$ be the singleton
containing
$
    \nicefrac{1}{2}\vec{\delta}_{s_{g_1}}
      +\nicefrac{1}{2}\vec{\delta}_{s_{g_2}}$.
Finally, take $\cU=\bigtimes_g\cU_{s_g}$.  This uncertainty set is
$s$-rectangular (indeed, with one action it is also
$(s,a)$-rectangular).  The line segment is given in halfspace representation by
forcing all elements outside $\{s_{g_1},s_{g_2}\}$ to zero, requiring the
two remaining elements to be nonnegative, and requiring their sum to be
one.  If the predecessors coincide, the segment is a singleton.  All singleton
rows are fixed by rational equalities.  Thus the required
halfspace descriptions have polynomial size.

Write $v_g=V_\cM^\pi(s_g)$. 
The fixed-policy Bellman equations give
\begin{equation}
  v_g=
  \begin{cases}
     \gamma\min\{v_{g_1},v_{g_2}\},
       &\text{if $g$ is an AND gate},\\[2mm]
     \dfrac{\gamma}{2}(v_{g_1}+v_{g_2}),
       &\text{if $g$ is an OR gate}.
  \end{cases}
\label{eq:srect-circuit-gate-values}
\end{equation}
Let $h(g)$ be the maximum number of internal gates on a path from $g$ to
an input. We prove by induction on $h(g)$ that $v_g=0$ if $g$ is false
and $v_g\geq 4^{-h(g)}$ if $g$ is true. At an input, $h(g)=0$ and the
values are $0$ and $1$, respectively. At an internal gate $g$, each true
predecessor has value at least $4^{1-h(g)}$ by induction. For an AND gate,
a false predecessor makes the minimum in~\eqref{eq:srect-circuit-gate-values}
zero. If both predecessors are true, $v_g\geq \nicefrac{1}{2}\,4^{1-h(g)}
\geq 4^{-h(g)}$. For an OR gate, two false predecessors give value zero,
and any true predecessor contributes at least $\nicefrac{1}{4}\,4^{1-h(g)}
=4^{-h(g)}$ to $v_g$. Since $h(o)\leq N$, the threshold $\kappa=4^{-N}$ gives
\[
    C\text{ evaluates to true}
      \quad\Longleftrightarrow\quad
    V_\cM^\pi(s_o)\geq\kappa.
\]
The denominator $4^N$ has $O(N)$ bits.  The states, local transition
constraints, rewards, unique policy, and threshold can all be emitted by a
deterministic logspace transducer.  This proves $\sP$-hardness under the
claimed restrictions.  The same result for concurrent-game semantics follows from
Lemma~\ref{lem:srect-static-game-equivalence}.
\end{proof}

\begin{remark}
\label{rem:irrational-scope}
Fixing a rational policy makes $\vec{Q}_s^\pi$ a constant rational
matrix.  If the policy varies, the products
$\pi(s)(a)\vec{v}(s')$ become bilinear, so
\eqref{eq:srect-policy-eval-lp} is no longer an LP.  An exact memoryless
optimizer can also require irrational probabilities, as
Theorem~\ref{thm:irrational-policy} shows.  The evaluation LP therefore
does not by itself yield a polynomially encoded certificate, or an
$\sNP$ upper bound, for policy existence.
\end{remark}

\begin{theorem}[Irrational optimal randomization~{\cite[Proposition~6.2]{DBLP:journals/corr/abs-2610-02131}}]
\label{thm:irrational-policy}
There exists an $s$-rectangular RMDP with a rational discount factor, rational
rewards, and rational polytopic uncertainty sets such that every optimal
memoryless randomized policy assigns an irrational probability to an action.
\end{theorem}

\begin{proof}
We use the example of Zhong and Ye with the rewards halved, the
two actions interchanged, and the sole action at each absorbing state
duplicated. The RMDP
$\cM_{\mathrm{irr}}=(S,A,\cU,R,s,\gamma)$
has states $S=\{s,g,z\}$, actions $A=\{a,b\}$, and discount factor
$\gamma=\nicefrac{1}{2}$.  The rewards are
$R(s,a)=R(s,b)=R(z,a)=R(z,b)=0,$ and $R(g,a)=R(g,b)=\nicefrac{1}{2}$.
Both actions deterministically self-loop at $g$ and at $z$.  Write
$V=V^*_{\cM_{\mathrm{irr}}}$.  Every policy attains $V(g)=1$ and $V(z)=0$.

At $s$ the solid and dashed edges in Figure~\ref{fig:irrational-rmdp}
define deterministic transition blocks $\vec{u}_s^L$ and
$\vec{u}_s^R$, respectively. Set
$\cU_s=\operatorname{conv}\{\vec{u}_s^L,\vec{u}_s^R\}$.
The absorbing states $g$ and $z$ have singleton uncertainty sets, and
$\cU=\cU_s\times\cU_g\times\cU_z$. For the rational halfspace description
of $\cU_s$, write $t=\vec{u}_s(s,b,g)$ and impose
\[
\begin{aligned}
 \vec{u}_s(s,a,s)&=\vec{u}_s(s,b,g)=t,\\
 \vec{u}_s(s,a,g)&=\vec{u}_s(s,b,z)=1-t,\\
 \vec{u}_s(s,a,z)&=\vec{u}_s(s,b,s)=0,
 \qquad 0\leq t\leq1.
\end{aligned}
\]
The endpoints $t=1$ and $t=0$ give $\vec{u}_s^L$ and
$\vec{u}_s^R$, respectively. Thus $\cU$ is $s$-rectangular,
with the two action rows at $s$ coupled by their common parameter $t$.

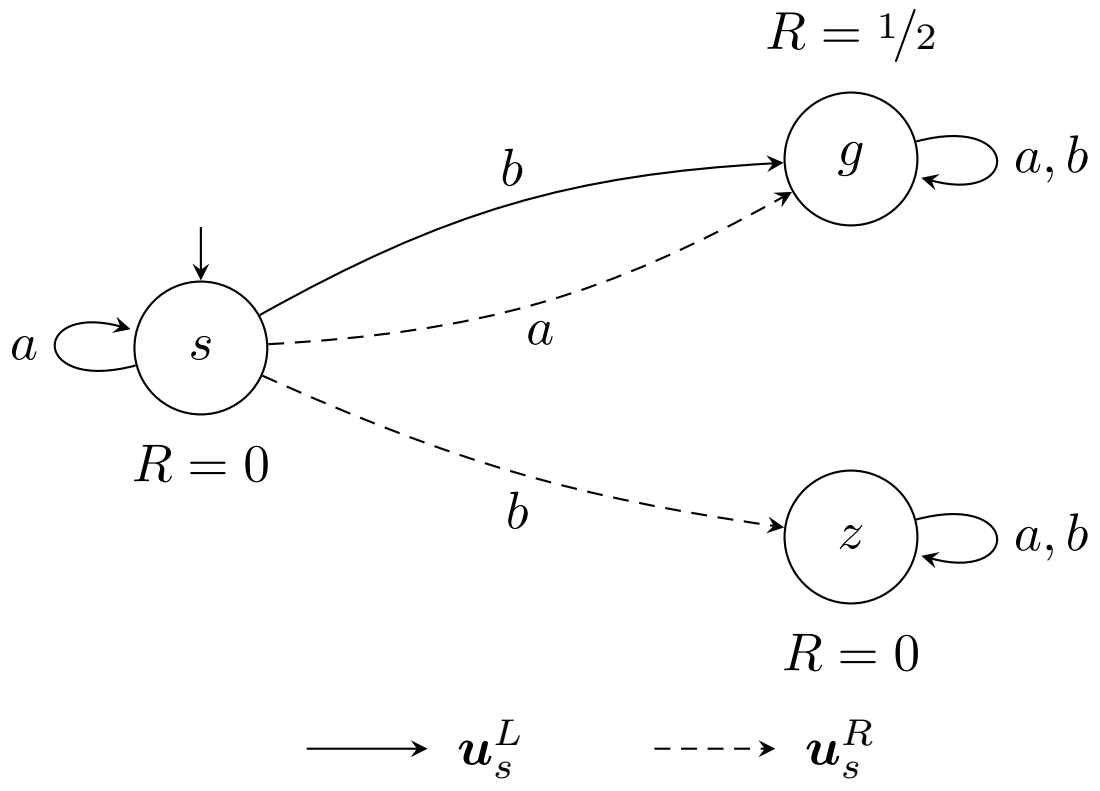
\begin{figure}[t]
\centering
\begin{tikzpicture}[>=stealth,
    action/.style={minimum size=1mm,inner sep=0pt,fill=black,circle},
    transition/.style={->},
    vertexR/.style={transition,densely dashed}]

    \node[state] (s) at (0,0) {$s$};
    \node[state] (g) at (4.3,1.25) {$g$};
    \node[state] (z) at (4.3,-1.25) {$z$};

    \node[below=2pt of s] {$R=0$};
    \node[above=2pt of g] {$R=\nicefrac{1}{2}$};
    \node[below=2pt of z] {$R=0$};

    \draw[->] (0,0.8) -- (s);

    \path[transition]
        (s) edge[loop left] node[edge label,left] {$a$} (s)
        (s) edge[bend left=13] node[edge label,above] {$b$} (g);

    \path[vertexR]
        (s) edge[bend right=13] node[edge label,below] {$a$} (g)
        (s) edge[bend right=8] node[edge label,below] {$b$} (z);

    \path[transition]
        (g) edge[loop right] node[edge label,right] {$a,b$} (g)
        (z) edge[loop right] node[edge label,right] {$a,b$} (z);

    \draw[transition] (0.7,-2.65) -- +(0.8,0)
        node[right=2pt] {$\vec{u}_s^L$};
    \draw[vertexR] (3.0,-2.65) -- +(0.8,0)
        node[right=2pt] {$\vec{u}_s^R$};
\end{tikzpicture}
\caption{The three-state RMDP in Theorem~\ref{thm:irrational-policy}.
At $s$, solid edges give the deterministic transitions of
$\vec u_s^L$ and dashed edges those of $\vec u_s^R$.
The self-loops at $g$ and $z$ apply to both blocks.}
\label{fig:irrational-rmdp}
\end{figure}

Let $x\in[0,1]$ be the probability with which a memoryless randomized policy
chooses $a$ at $s$, so that it chooses $b$ with probability $1-x$.  Write
$v=V(s)$.  Because the immediate reward at $s$ is zero and the largest
continuation value is $V(g)=1$, we have $0\leq v\leq\nicefrac{1}{2}$.
The Bellman expressions against $\vec{u}_s^L$ and
$\vec{u}_s^R$, respectively, are
\[
    L_v(x)=\frac{xv+1-x}{2},
    \qquad R_v(x)=\frac{x}{2}.
\]
Since the expression is affine in the uncertainty parameter, its minimum over
the line segment $\cU_s$ is attained at one of the two vertices.  The robust
Bellman equation at $s$ is therefore
\begin{equation}
    v=\max_{x\in[0,1]}\min\{L_v(x),R_v(x)\}.
\label{eq:irrational-bellman}
\end{equation}

For $0\leq v\leq\nicefrac{1}{2}$, the function $L_v$ is strictly decreasing in $x$ and
$R_v$ is strictly increasing.  Consequently, the unique maximizer in
\eqref{eq:irrational-bellman} is their point of intersection.  Denoting it by
$x_v$, we obtain
\[
    \frac{x_v v+1-x_v}{2}=\frac{x_v}{2},
    \qquad\text{and hence}\qquad
    x_v=\frac{1}{2-v}.
\]
Here $\nicefrac{1}{2}\leq x_v\leq\nicefrac{2}{3}$. At the intersection the value is $\nicefrac{x_v}{2}$,
so the fixed-point equation becomes
\[
    v=\frac{1}{4-2v}.
\]
Its two algebraic solutions are $1\pm\nicefrac{\sqrt2}{2}$, and the unique one in
$[0,\nicefrac{1}{2}]$ is
\[
    v=1-\frac{\sqrt2}{2}.
\]
Substitution into the unique maximizing probability gives
\[
    \pi^*(s)(a)=x_v
      =\frac{1}{2-v}
      =2-\sqrt2,
    \qquad
    \pi^*(s)(b)=1-x_v=\sqrt2-1.
\]
Any memoryless policy optimal from $s$ has value $V$ at all three
states, since $g$ and $z$ have values one and zero under every policy.
By the policy-evaluation equation, its action distribution at $s$
therefore attains the maximum in
\eqref{eq:irrational-bellman}. The maximizer is unique, so every such
policy must use these irrational probabilities.
\end{proof}

The value $1-\nicefrac{\sqrt{2}}{2}$ is itself irrational. Thus the
denominator bound used in Section~\ref{sec:bellman-fixed-points} to
recover the exact value from an approximation no longer applies.
For policy existence it suffices to decide whether the value is at
least the given rational threshold. We first relate this comparison
to the corresponding problem for concurrent games.

\subsection{Equivalence with Concurrent Stochastic Games}
\label{sec:srect-concurrent-games}

In a concurrent game, one mixed move by the minimizing player determines
a successor distribution for each possible move by the maximizing player.
These distributions form a single state block in an $s$-rectangular RMDP.
Conversely, we can represent a state block by a mixed move and enforce its
halfspace constraints by giving the maximizing player additional actions.

\begin{definition}[Zero-sum CSG]
A discounted two-player zero-sum concurrent stochastic game (CSG) is a tuple
$G=(S,A,(B_s)_{s\in S},P,R,\sinit,\gamma)$, where $S,\sinit$, and $\gamma$
are as for MDPs. The maximizing and minimizing players have nonempty finite
action sets $A$ and $B_s$, respectively, at state $s$. Both choose their actions
$a\in A$ and $b\in B_s$ simultaneously, and the next state $t$ is drawn
from $P(s,a,b)\in\cD(S)$. The maximizing player receives $R(s,a,b,t)\in\bR$
and the minimizing player receives $-R(s,a,b,t)$.
\end{definition}

We use a common action set $A$ by duplicating an available maximizing
action at states with fewer actions. The transition probabilities, rewards,
discount factor $\gamma\in(0,1)$, and threshold $\kappa$ are rational
and encoded in binary.
Policies in games are more commonly called \emph{strategies}.
For randomized strategies $\mu,\nu$ of the maximizing and
minimizing players based on the observed history of states and joint actions, the value from $s$ is
\[
 V_G(s)=\sup_\mu\inf_\nu\,
 \mathbb E_s^{\mu,\nu}\!\left[\sum_{t=0}^\infty
 \gamma^t R(s_t,a_t,b_t,s_{t+1})\right].
\]
Write $\sCSG$ for the discounted value-threshold problem, which asks
whether $V_G(\sinit)\geq\kappa$. For the normalized discounted sum,
we scale $R$ by the factor $1-\gamma$.

Write $\operatorname{val}_{a,b}$ for the value of a matrix game with
maximizing rows $a$ and minimizing columns $b$. With expected immediate
reward $r(s,a,b)=\sum_{t\in S}P(s,a,b)(t)R(s,a,b,t)$, the Shapley
operator of $G$ is
\begin{equation}
    T(\vec v)(s)=\operatorname{val}_{a,b}\!
       \left[r(s,a,b)+\gamma\sum_{t\in S}P(s,a,b)(t)\vec v(t)\right].
    \label{eq:posslp-shapley}
\end{equation}
It is a $\gamma$-contraction in the $L_\infty$ norm with unique fixed
point $V_G$~\cite{Shapley1953}.

\begin{theorem}[Equivalence with concurrent stochastic games]
\label{thm:srect-concurrent-games}
The robust policy existence problem for $s$-rectangular RMDPs with
rational convex polytopic uncertainty in halfspace representation and
$\sCSG$ are polynomial-time many-one equivalent. Both reductions
preserve the initial value and the threshold. The reduction from
CSGs to RMDPs also preserves the discount factor, and the reduction
from RMDPs to CSGs preserves the state space and the entire value vector.
\end{theorem}

\begin{proof}
\textbf{From CSGs to RMDPs.}
Given a game $G$, we retain the maximizing player's actions and the
discount factor $\gamma$.
For each $s\in S$, introduce an RMDP state $s^\circ$. For each
$t\in S_{sab}=\operatorname{supp}P(s,a,b)$, introduce a state
$e(s,a,b,t)$ recording the transition into $t$. Write $\ell(q)$ for the
current game state at $q$, so $\ell(s^\circ)=s$ and $\ell(e(s,a,b,t))=t$.
The RMDP starts at $\sinit^\circ$. Its reward $R'(q,a)=\rho(q)$ is
independent of the action, with
\[
    \rho(s^\circ)=0,\qquad \rho(e(s,a,b,t))=\frac{R(s,a,b,t)}{\gamma}.
\]
The RMDP thus outputs each game reward one step later. Dividing by $\gamma$
compensates for that extra step of discounting.

At a state $q$ with $\ell(q)=s$, each $b\in B_s$ defines a transition
block $\vec u_q^b$. Its row for action $a$ assigns probability
$P(s,a,b)(t)$ to $e(s,a,b,t)$ for $t\in S_{sab}$, and zero elsewhere.
Set $\cU_q=\operatorname{conv}\{\vec u_q^b \mid b\in B_s\}$ and take
the product of these sets over all RMDP states. A distribution on $B_s$
now specifies one block for all of the agent's actions.
Recording the minimizing action $b$ in the successor lets us recover
all the mixture weights from a single row.

\smallskip
\noindent
\emph{Halfspace representation.}
Fix $a_0\in A$. For a candidate block $\vec u_q$, the mass that
row $a_0$ assigns to transitions recording $b$ is
\[
    y_b(\vec u_q)=
    \sum_{t\in S_{sa_0b}}\vec u_q(q,a_0,e(s,a_0,b,t)).
\]
Require $y_b(\vec u_q)\geq0$, $\sum_{b\in B_s}y_b(\vec u_q)=1$,
and, for every $a,b$ and $t\in S_{sab}$,
\[
    \vec u_q(q,a,e(s,a,b,t))
       =P(s,a,b)(t)\,y_b(\vec u_q).
\]
Set all unlisted elements to zero. These equations recover the unique
convex combination $\vec u_q=\sum_b y_b(\vec u_q)\vec u_q^b$,
so $\cU_q$ is a simplex. Substituting the displayed linear expressions
for $y_b$ and writing each equality as two inequalities gives the required
halfspaces in the transition elements. There is one extra state per
supported transition, and all coefficients and rewards have polynomial
bit length. Hence the RMDP and its local descriptions have polynomial size
and can be constructed in polynomial time.

\smallskip
\noindent
\emph{Equality of values.}
Put $W(q)=\rho(q)+V_G(\ell(q))$.
For $\ell(q)=s$, the robust Bellman operator
in~\eqref{eq:srect-game-bellman} gives
\[
\begin{aligned}
 T_{\mathrm{game}}(W)(q)
   &=\rho(q)+\operatorname{val}_{a,b}\!
       \left[\gamma\sum_{t\in S_{sab}} P(s,a,b)(t)\,W(e(s,a,b,t))\right]\\
   &=\rho(q)+\operatorname{val}_{a,b}\!
       \left[\sum_{t\in S_{sab}} P(s,a,b)(t)
          \bigl(R(s,a,b,t)+\gamma V_G(t)\bigr)\right]\\
   &=\rho(q)+V_G(s)=W(q).
\end{aligned}
\]
The first equality uses the common mixture over columns in $\cU_q$.
The last follows from Shapley's equation~\eqref{eq:posslp-shapley}.
The Bellman operator is a contraction, so $W$ is the optimal
concurrent-game value vector. Lemma~\ref{lem:srect-static-game-equivalence}
gives the same optimum under static semantics and a memoryless randomized
policy attaining it. Since $\rho(\sinit^\circ)=0$, the RMDP meets
threshold $\kappa$ exactly when $V_G(\sinit)\geq\kappa$.

\smallskip
\noindent
\textbf{From RMDPs to CSGs.}
Let $\cM=(S,A,\cU,R,\sinit,\gamma)$ be an $s$-rectangular RMDP.
Giving the minimizing player one action per vertex of $\cU_s$ could
require exponentially many actions. We use the halfspace description
$(\vec D_s,\vec b_s)$ directly. By minimax, as in the proof of
Lemma~\ref{lem:srect-static-game-equivalence}, we can write
\eqref{eq:srect-game-bellman} as
\[
    T_{\mathrm{game}}(\vec v)(s)=
      \min_{\vec u_s\in\cU_s}\max_{a\in A}
      \left\{R(s,a)+\gamma\sum_{t\in S}\vec u_s(s,a,t)\vec v(t)\right\}.
\]
Put $m=|A|$. The minimizing player has one action for each
$(b,t)\in A\times S$. At state $s$, identify the index $(s,b,t)$
of a block $\vec u_s$ with $(b,t)$. A distribution $\vec y\in\cD(A\times S)$
represents $\vec u_s$ if $\vec u_s(s,b,t)=m\vec y(b,t)$ for every $(b,t)$.
As each of the $m$ rows has sum one, the distributions representing
admissible blocks are precisely
\[
 Y_s=\{\vec y\in\cD(A\times S)\mid m\vec D_s\vec y\leq\vec b_s\}.
\]
We first restrict the minimizing player to $Y_s$ and then enforce this
restriction by adding actions for the maximizing player.

\smallskip
\noindent
\emph{Transitions and rewards.}
A draw $(b,t)$ samples the successor for action $a$ only when $a=b$.
Otherwise the game stays at $s$. We adjust the rewards and discount
to preserve the fixed point despite these self-loops. Set
\[
 \alpha=\frac{1}{1+(m-1)\gamma},
 \qquad
 \beta=\frac{m\gamma}{1+(m-1)\gamma}.
\]
The game has discount factor $\beta\in(0,1)$. When the maximizing
player chooses $a$ and the minimizing player chooses $(b,t)$, the
successor is $t$ if $a=b$ and $s$ otherwise. Denote this successor
by $f_s(a,b,t)$. Pay $\alpha R(s,a)$ to the maximizing player.
For any $\vec y\in\cD(A\times S)$ put
\[
 g_{s,\vec v}(\vec y)=\max_{a\in A}
 \left\{\alpha R(s,a)+\beta\sum_{b\in A,\,t\in S}
               \vec y(b,t)\vec v(f_s(a,b,t))\right\}.
\]
For $\vec y=\nicefrac{\vec u_s}{m}\in Y_s$, the probability of $a=b$ is $\nicefrac{1}{m}$
for every $a$. Since $\nicefrac{\beta}{m}=\alpha\gamma$ and
$\beta(1-\nicefrac{1}{m})=1-\alpha$, we obtain
\begin{equation}
 \min_{\vec y\in Y_s}g_{s,\vec v}(\vec y)
    =\alpha T_{\mathrm{game}}(\vec v)(s)+(1-\alpha)\vec v(s).
 \label{eq:posslp-self-loop}
\end{equation}

\smallskip
\noindent
\emph{Enforcing the halfspace constraints.}
Fix $s$ and write $\vec C=m\vec D_s$ and $\vec d=\vec b_s$.
Add a zero row with right-hand side zero, and let $I_s$ index all
the rows, including this extra row. Define
\[
 e(\vec y)=\max_{i\in I_s}\{(\vec C\vec y)(i)-\vec d(i)\}.
\]
Thus $e(\vec y)\geq0$, with equality exactly on $Y_s$.
The maximizing player now chooses $(a,i)\in A\times I_s$. For a
constant $K_s>0$ to be chosen below, use the same successor as before
against the minimizing action $j=(b,t)$ and pay
\[
 \alpha R(s,a)+K_s\bigl(\vec C(i,j)-\vec d(i)\bigr).
\]
We duplicate actions where necessary to obtain a common maximizing
action set. For fixed $\vec y$, maximizing over $a$ and $i$ separately
gives $g_{s,\vec v}(\vec y)$ and $K_s e(\vec y)$, respectively.
Thus by minimax the Shapley operator of the resulting game is
\begin{equation}
 \widehat T(\vec v)(s)=
 \min_{\vec y\in\cD(A\times S)}
       \{g_{s,\vec v}(\vec y)+K_s e(\vec y)\}.
 \label{eq:posslp-penalty}
\end{equation}

To bound $K_s$, put
$B=\max\{1,\nicefrac{\max_{s,a}|R(s,a)|}{(1-\gamma)}\}$.
For $\norminf{\vec v}\leq B$, each affine function in the definition
of $g_{s,\vec v}$ is $B$-Lipschitz in the $L_1$ norm, and so is
their maximum. Set $E=\max_{i,j}(\vec C(i,j)-\vec d(i))$ and consider
the rational polytope
\[
 \left\{(\vec y,e)\mid \vec y\in\cD(A\times S),\quad
 0\leq e\leq E,\quad \vec C\vec y-\vec d\leq e\vec 1\right\}.
\]
By the proof of Lemma~\ref{lem:vertex-size}, we can compute an integer
$Q\geq1$ of polynomial encoding length such that every vertex with
positive last element has last element at least $\nicefrac{1}{Q}$. Indeed, if
there are $q$ variables and the absolute values of the coefficients
after clearing denominators are at most $U\geq1$, take $Q=q!\,U^q$.

Express $(\vec y,e(\vec y))$ as a convex combination of vertices.
The total weight of vertices with positive last element is at most
$Qe(\vec y)$. Replace each such vertex by the same point
$(\vec y_0,0)$ with $\vec y_0\in Y_s$. The new convex combination
gives $(\vec y',0)$ with $\vec y'\in Y_s$ and
$\|\vec y-\vec y'\|_1\leq2Qe(\vec y)$, since two distributions
have $L_1$ distance at most two. Hence
\[
 g_{s,\vec v}(\vec y')\leq g_{s,\vec v}(\vec y)+2BQe(\vec y).
\]
Since $e$ vanishes on $Y_s$, taking $K_s=2BQ$
in~\eqref{eq:posslp-penalty} gives exactly the minimum
in~\eqref{eq:posslp-self-loop} for $\norminf{\vec v}\leq B$.

In particular, $\norminf{V_\cM^*}\leq B$, so
$\widehat T(V_\cM^*)=\alpha V_\cM^*+(1-\alpha)V_\cM^*=V_\cM^*$.
The game operator is a $\beta$-contraction and its fixed point is
unique. The game has polynomially many actions and all its data have
polynomial encoding length. Keeping $\sinit$ and $\kappa$ completes
the reduction.
\end{proof}

\subsection{\texorpdfstring{$\sPOSSLP$}{PosSLP}-Completeness}
\label{sec:srect-posslp-complete}

A \emph{straight-line program} (SLP) computes an integer from the
constants $0,1$ using the operations $+,-,\times$. The problem
$\sPOSSLP$ asks whether this integer is strictly
positive~\cite{DBLP:journals/siamcomp/AllenderBKM09}. We call a
problem $\sPOSSLP$-complete if it is polynomial-time many-one
equivalent to $\sPOSSLP$.

\begin{theorem}[$\sPOSSLP$-completeness]
\label{thm:srect-posslp-complete}
The robust policy existence problem for $s$-rectangular RMDPs with
rational convex polytopic uncertainty in halfspace representation and
the discounted value-threshold problem for CSGs are both
$\sPOSSLP$-complete. For RMDPs this holds under both static and
concurrent-game semantics. For both problems the result also holds
for every fixed rational discount factor in $(0,1)$.
\end{theorem}

We first prove hardness at a fixed discount. For the upper bound we
consider an arbitrary rational discount given in binary. By
Theorem~\ref{thm:srect-concurrent-games} it suffices to decide
$\sCSG$. We show how to do so in polynomial time with a $\sPOSSLP$
oracle and then reduce the oracle computation to a single instance
of $\sPOSSLP$.

\subsubsection*{Hardness at a Fixed Discount}

\begin{lemma}
\label{lem:srect-posslp-hardness}
For every fixed rational $\gamma\in(0,1)$, both problems in
Theorem~\ref{thm:srect-posslp-complete} are $\sPOSSLP$-hard at
threshold zero. For CSGs, two actions per player and deterministic
transitions suffice. For RMDPs, two agent actions and at most two
deterministic transition blocks as vertices of each local uncertainty
set suffice. The uncertainty can be chosen to violate
$(s,a)$-rectangularity. At $\gamma=\nicefrac{3}{4}$ the RMDP rewards
can be restricted to $\{-\nicefrac{1}{4},0,\nicefrac{1}{4}\}$.
\end{lemma}

\begin{proof}
Given an SLP, the construction of Asadi and
Chatterjee~\cite[Section~8.1]{AsadiChatterjee2026} gives a concurrent
reachability game whose value $p$ is at least $\nicefrac{1}{2}$
exactly when the program has positive output. Each player has two
actions, all transitions are deterministic, and the graph outside
the winning and losing terminals is acyclic. Thus every play reaches
a terminal within $L=|S|$ steps.

Use time-indexed copies of the game states up to time $L$, retaining
each terminal outcome reached early. Pay zero before time $L$.
From time $L$ onwards, pay $\nicefrac{(1-\gamma)}{2}$ at the winning terminal
and $-\nicefrac{(1-\gamma)}{2}$ at the losing terminal. The discounted value is
\[
    \gamma^L\left(p-\frac12\right).
\]
The game has polynomial size and deterministic transitions. Comparing
its value with zero proves hardness for $\sCSG$.

Apply the first reduction of Theorem~\ref{thm:srect-concurrent-games},
duplicating actions where necessary. Each minimizing action gives one
block with a point mass in every row. The successors record the
minimizing action, so the two blocks differ in both rows. Taking one
row from each block violates the requirement that both rows use the
same mixture. Thus the uncertainty is $s$-rectangular and fails to be
$(s,a)$-rectangular. The reduction preserves the discount factor and
the initial value. At $\gamma=\nicefrac{3}{4}$, dividing the game
rewards by $\gamma$ gives RMDP rewards $0$ and $\pm\nicefrac{1}{6}$.
Multiplying all rewards by $\nicefrac{3}{2}$ preserves comparison
with zero.
\end{proof}

\subsubsection*{Optimality Conditions and Separation}

Section~\ref{sec:bellman-fixed-points} used a denominator bound to
recover a rational value. Here the value can be irrational, but we
only need to separate it from a rational threshold whenever they
differ. We also need to bound the positive probabilities and slacks
of one choice of optimal strategies away from zero. This second bound
limits the range of exponents used to scale the local matrix games.

Fix a discounted game $G$ and threshold $\kappa$. Divide all rewards
and $\kappa$ by the same positive rational number
\[
    4\max\left\{1,\frac{\max_{s,a,b}|r(s,a,b)|}{1-\gamma}\right\}.
\]
This preserves the threshold comparison. We use $G$, $r$, and $\kappa$
for the scaled data in what follows. The fixed point $\vec v^*=V_G$
of~\eqref{eq:posslp-shapley} now satisfies
$\norminf{\vec v^*}\leq\nicefrac{1}{4}$.
At each state $s$, subtract the proposed value
$\vec v(s)$ from every entry of the local matrix game and put
\begin{equation}
    \vec M_s(\vec v)(a,b)=
      r(s,a,b)+\gamma\sum_{t\in S}P(s,a,b)(t)\vec v(t)-\vec v(s).
    \label{eq:posslp-centered}
\end{equation}
Thus $\operatorname{val}(\vec M_s(\vec v^*))=0$ at every state.
Writing $\|\cdot\|_{\max}$ for the largest absolute matrix element,
we have
\begin{equation}
 \|\vec M_s(\vec v)-\vec M_s(\vec z)\|_{\max}
       \leq (1+\gamma)\norminf{\vec v-\vec z}
       \leq 2\norminf{\vec v-\vec z}.
 \label{eq:posslp-matrix-error}
\end{equation}

Choose optimal distributions $\vec x_s^*\in\cD(A)$ and
$\vec y_s^*\in\cD(B_s)$ in the matrix game at $\vec v^*$. Then
\begin{equation}
 \vec M_s(\vec v^*)\vec y_s^*\leq\vec 0,\qquad
 \vec M_s(\vec v^*)^{\T}\vec x_s^*\geq\vec 0.
 \label{eq:posslp-saddle}
\end{equation}
Index all row and column actions separately, including their state,
by $i\in\{1,\ldots,N\}$, where $N=\sum_{s\in S}(|A|+|B_s|)$.
Associate with each index a probability $a_i$ and a slack $b_i$ by
\begin{equation}
 (a_i,b_i)=
 \begin{cases}
  \bigl(\vec x_s^*(a),-(\vec M_s(\vec v^*)\vec y_s^*)(a)\bigr)
       &\text{for row $a$ at $s$},\\
  \bigl(\vec y_s^*(b),(\vec M_s(\vec v^*)^{\T}\vec x_s^*)(b)\bigr)
       &\text{for column $b$ at $s$}.
 \end{cases}
 \label{eq:posslp-probability-slack}
\end{equation}
The scaling gives $0\leq a_i,b_i\leq1$. For each player at each state
the sum of the products $a_i b_i$ is zero, since
$(\vec x_s^*)^{\T}\vec M_s(\vec v^*)\vec y_s^*=0$.
Consequently $a_i b_i=0$ for every $i$.

\begin{lemma}[Separation]
\label{lem:posslp-separation}
In polynomial time we can compute a positive integer $H$ in binary
such that
\[
 \vec v^*(\sinit)\ne\kappa\quad\Longrightarrow\quad
 |\vec v^*(\sinit)-\kappa|\geq 2^{-H}.
\]
Moreover, the optimal distributions can be chosen so that every
positive $a_i$ and every positive $b_i$ is at least $2^{-H}$.
\end{lemma}

\begin{proof}
Introduce real variables for $\vec v$, the distributions $\vec x_s,\vec y_s$,
and the probabilities $a_i$ and slacks $b_i$. Impose the simplex constraints,
the inequalities in~\eqref{eq:posslp-saddle}, and the defining equations
in~\eqref{eq:posslp-probability-slack}, replacing $\vec v^*,\vec x_s^*,\vec y_s^*$
by $\vec v,\vec x_s,\vec y_s$, respectively. The two inequalities
force the local matrix values to be zero. Thus in every solution
$\vec v$ is the unique fixed point of $T$. For each $w$ among the
$a_i$, the $b_i$, and $\vec v(\sinit)-\kappa$, introduce a fresh
real variable $u_w$ and impose
\[
                  w=0\quad\lor\quad w u_w=1.
\]
The resulting semialgebraic set is nonempty, since we can extend any
choice of optimal distributions at $\vec v^*$ by setting $u_w=\nicefrac{1}{w}$
when $w\ne0$ and $u_w=0$ otherwise. Let $d$ be the total number of
variables, including the $u_w$, and let $L$ be the length of the
formula after clearing denominators, increased to $4$ if necessary.
Both $d$ and $L$ are polynomially
bounded in the input length. By the bound of
Schaefer and \v{S}tefankovi\v{c}~\cite[Corollary~3.1]{SchaeferStefankovic2017},
the set contains a point at distance at most $2^{L^{8d}}$ from the
origin. We may therefore take
\[
    H=L^{8d},\qquad \log_2 H=8d\log_2 L.
\]
Thus $H$ has polynomial binary encoding length and can be computed
in polynomial time by repeated squaring. At the point supplied by the
bound, every nonzero $w$ satisfies $|w|=\nicefrac{1}{|u_w|}\geq 2^{-H}$. This
proves both claims for the same choice of optimal distributions.
\end{proof}

\begin{remark}
\label{rem:srect-real-hierarchy}
The simplex constraints and~\eqref{eq:posslp-saddle} already give an
$\exists\bR\cap\forall\bR$ upper bound. Every solution has the same
value vector. Adding $\vec v(\sinit)\geq\kappa$ therefore gives an
existential formula for the yes instances of $\sCSG$, and adding
$\vec v(\sinit)<\kappa$ gives one for the no instances. Both have
polynomial size. Theorem~\ref{thm:srect-concurrent-games} transfers
the bound to robust policy existence.
\end{remark}

An approximation with error at most $2^{-H-2}$ suffices to distinguish
equality with the threshold from a strict inequality. However, $H$
can be exponential in the input length. The running time bound in
Theorem~\ref{thm:oracle-contraction} is polynomial in the requested
precision $H+2$. We need a running time polynomial in the
\emph{bit length} of $H$. We therefore represent approximate values
by straight-line programs and use a $\sPOSSLP$ oracle for comparisons.

\subsubsection*{Approximating the Value for Given Scales}

Fix one choice of optimal distributions from
Lemma~\ref{lem:posslp-separation} for the rest of the proof.
The algorithm has no access to these distributions. We first give a
method that improves an approximation by a prescribed, polynomial
number of bits. We then show how bounds on the probabilities and slacks
in~\eqref{eq:posslp-probability-slack} let us reach exponentially many
bits of precision in polynomially many updates.

\smallskip
\noindent
\textbf{Arithmetic with a $\sPOSSLP$ oracle.}
We represent a rational number by two integer SLPs giving its numerator
and positive denominator. We share all intermediate results. Each
addition, subtraction, multiplication, or division by a nonzero number
adds constantly many gates. For $b,d>0$ we have
\[
    \frac{a}{b}>\frac{c}{d}\quad\Longleftrightarrow\quad ad-bc>0.
\]
Thus one $\sPOSSLP$ query suffices for a strict comparison. Testing
both orders also decides equality. For division, we use the sign of
the divisor to keep the denominator positive. In particular, for
$q\in\bZ$ given in binary, repeated squaring constructs $2^q$ in
$O(\log(|q|+2))$ arithmetic operations.

The strongly polynomial LP algorithm of~\cite[Theorem~1]{OpenAI2026LP}
accesses scalar inputs only through the above arithmetic operations,
comparisons, and copying, with constants $0,1$. The number of steps,
including the bit cost of manipulating indices and explicit bit strings,
is polynomial in the numbers of variables and constraints. We can
therefore simulate the algorithm by storing the gate indices of each
numerator and denominator and answering comparisons as above. This
avoids expanding the integers computed by the SLPs. Hence we can solve
LPs with coefficients given by SLPs in $\sP^{\sPOSSLP}$ and retain
their solutions in the same representation. In particular, we can
evaluate $T$ by solving a matrix game at each state.

\begin{lemma}[Improving a given approximation]
\label{lem:posslp-refine}
Suppose $\vec z$ and $\varepsilon>0$ are rational and given by SLPs
with $\norminf{\vec z-\vec v^*}\leq\varepsilon$. Given a nonnegative
integer $\ell$ in unary, we can compute a rational vector $\vec z'$
represented by SLPs with $\norminf{\vec z'-\vec v^*}\leq2^{-\ell}\varepsilon$
in polynomial time with a $\sPOSSLP$ oracle.
\end{lemma}

\begin{proof}
Let $\operatorname{clip}$ project each element of a vector onto
$[-1,1]$. Consider the map on $[-1,1]^S$ given by
\[
 F(\vec h)=\operatorname{clip}\left(
       \frac{T(\vec z+\varepsilon\vec h)-\vec z}{\varepsilon}
                         \right).
\]
It is a $\gamma$-contraction with fixed point
$\vec h^*=\nicefrac{(\vec v^*-\vec z)}{\varepsilon}$, since $\norminf{\vec h^*}\leq1$.
Apply Theorem~\ref{thm:oracle-contraction} with
$b=\lceil-\log_2(1-\gamma)\rceil$ and precision $\ell$.
The integer $b$ is polynomially bounded in the binary input length.
For each dyadic query $\vec h$, evaluate $F(\vec h)$ exactly as above.
To compute $\rho_m(F(\vec h))$ as in
Section~\ref{sec:bellman-fixed-points}, use binary search on the integers
in $[-2^m,2^m]$ for each element. This takes $O(m+1)$ comparisons per
element. Theorem~\ref{thm:oracle-contraction} bounds the total number
of query and answer bits by a polynomial in $|S|,b,\ell$.
For the approximation $\vec h$ returned by the theorem, output
$\vec z+\varepsilon\vec h$. Its error satisfies
$\norminf{\vec z+\varepsilon\vec h-\vec v^*}
=\varepsilon\norminf{\vec h-\vec h^*}\leq2^{-\ell}\varepsilon$.
\end{proof}

Repeatedly gaining one bit would take too many updates. Instead,
we evaluate a pair of strategies chosen using the current approximation.
A weight $w_i$ for each action controls two bounds. Increasing $w_i$
allows a larger probability but requires a smaller slack. For suitable
weights, a single update can gain many bits. The proof bounds the number
of updates using the singular values of the scaled matrices. The
algorithm never needs to compute them.

\begin{lemma}[Approximation for given scales]
\label{lem:posslp-scaled-approximation}
Let $w_i=2^{\bar p_i}$ for $i=1,\ldots,N$ and $L=2^{-k}$, where the
integers $\bar p_i$ and the nonnegative integer $k$ are given in binary.
There is a deterministic algorithm with a $\sPOSSLP$ oracle that
either returns a vector $\vec z$ of rationals given by SLPs with
\begin{equation}
             \norminf{\vec z-\vec v^*}\leq 2^{-14}L^2
 \label{eq:posslp-scale-accuracy}
\end{equation}
or reports failure. It always returns such a vector if
\begin{equation}
           a_i\leq Lw_i,\qquad b_i\leq \nicefrac{L}{w_i}
                \qquad (1\leq i\leq N).
 \label{eq:posslp-scale-condition}
\end{equation}
Its running time is polynomial in the encoding length of the game
and the binary encoding lengths of $k$ and the $\bar p_i$.
\end{lemma}

\begin{proof}
Set $d_i=\min\{1,Lw_i\}$. At state $s$, write $\vec d_r,\vec d_c$
for the vectors of $d_i$ belonging to its rows and columns, respectively,
and $\vec D_r,\vec D_c$ for the corresponding diagonal matrices.
We suppress $s$ in this notation. Under~\eqref{eq:posslp-scale-condition}
we have
\begin{equation}
                 a_i\leq d_i,\qquad d_i b_i\leq L^2.
 \label{eq:posslp-scaled-slacks}
\end{equation}

\smallskip
\noindent
\textbf{One update.}
Maintain a rational vector $\vec z$ and an integer $j$ such that
$\norminf{\vec z-\vec v^*}\leq\varepsilon=2^{-j}$. Start at
$\vec z=\vec 0$ and $j=0$. While $j<2k$, we have
$\varepsilon\geq L^2$. At each state $s$, find
$\vec x_s\in\cD(A)$ and $\vec y_s\in\cD(B_s)$ satisfying
\begin{equation}
\begin{aligned}
  \vec x_s&\leq\vec d_r, &
  \vec y_s&\leq\vec d_c,\\
  \norminf{\vec D_c\vec M_s(\vec z)^{\T}\vec x_s}
          &\leq3\varepsilon, &
  \norminf{\vec D_r\vec M_s(\vec z)\vec y_s}
          &\leq3\varepsilon.
\end{aligned}
\label{eq:posslp-local-lp}
\end{equation}
These are linear constraints. If they are infeasible, report failure.
Under~\eqref{eq:posslp-scale-condition} the optimal distributions are
feasible. Indeed, at $\vec v^*$ the scaled slacks are at most $L^2$
by~\eqref{eq:posslp-scaled-slacks}. Replacing $\vec v^*$ by $\vec z$
changes each scaled element by at most $2\varepsilon$
by~\eqref{eq:posslp-matrix-error}.

Fix any feasible distributions at all states. Write
$\vec r_{\vec x,\vec y}$ and $\vec P_{\vec x,\vec y}$ for the expected
reward vector and transition matrix under these two memoryless strategies.
Compute their value $\vec z'$ by solving
\[
    (\vec I-\gamma\vec P_{\vec x,\vec y})\vec z'
          =\vec r_{\vec x,\vec y}.
\]
The matrix is invertible since $\vec P_{\vec x,\vec y}$ is stochastic
and $\gamma<1$. To decide how many bits of accuracy we have gained, compute
\begin{equation}
 \begin{aligned}
    E(\vec z')&=\frac{\norminf{T(\vec z')-\vec z'}}{1-\gamma},\\
    \norminf{\vec z'-\vec v^*}&\leq E(\vec z')
       \leq\frac{1+\gamma}{1-\gamma}\norminf{\vec z'-\vec v^*}.
 \end{aligned}
 \label{eq:posslp-residual}
\end{equation}
Both inequalities follow from contraction of $T$.
By binary search find the largest $j'\in\{j+1,\ldots,2k\}$ with
$E(\vec z')\leq2^{-j'}$. If such a $j'$ exists, continue with
$(\vec z',j')$. Otherwise apply Lemma~\ref{lem:posslp-refine} to the
current $\vec z,\varepsilon$ with $\ell=1$ and increase $j$ by one.
Thus each update preserves the error bound, even if
\eqref{eq:posslp-scale-condition} does not hold.

\smallskip
\noindent
\textbf{Accuracy of strategy evaluation.}
Assume~\eqref{eq:posslp-scale-condition} holds. To bound the number
of updates, we consider the residual of the chosen strategies at
$\vec v^*$. For each state $s$, put
\[
 \widehat{\vec M}_s=\vec D_r\vec M_s(\vec v^*)\vec D_c,\qquad
 \vec u=\vec D_r^{-1}\vec x_s,\qquad
 \vec q=\vec D_c^{-1}\vec y_s.
\]
The LPs in~\eqref{eq:posslp-local-lp} use the current approximation
$\vec z$, so $\vec u$ and $\vec q$ may change at each update.
The diagonal matrices depend only on $L$ and the $w_i$, which we
fix before the first update. Hence the same matrices $\widehat{\vec M}_s$
and the same singular values apply to every update.

The first two inequalities in~\eqref{eq:posslp-local-lp} imply
$\|\vec u\|_2,\|\vec q\|_2\leq\sqrt N$. The remaining inequalities
and~\eqref{eq:posslp-matrix-error} give
\[
 \|\widehat{\vec M}_s\vec q\|_2\leq5\sqrt N\,\varepsilon,
 \qquad
 \|\widehat{\vec M}_s^{\T}\vec u\|_2\leq5\sqrt N\,\varepsilon.
\]
Consider a singular value decomposition
$\widehat{\vec M}_s=\sum_\ell\sigma_\ell\vec l_\ell\vec r_\ell^{\T}$,
where the sum ranges over the positive singular values.
For each $\ell$, both $|\vec l_\ell^{\T}\vec u|$ and
$|\vec r_\ell^{\T}\vec q|$ are at most
$\min\{\sqrt N,\nicefrac{5\sqrt N\,\varepsilon}{\sigma_\ell}\}$.
For example,
$\sigma_\ell|\vec l_\ell^{\T}\vec u|
 =|\vec r_\ell^{\T}\widehat{\vec M}_s^{\T}\vec u|
 \leq5\sqrt N\,\varepsilon$.
Consequently,
\begin{equation}
\begin{aligned}
 \bigl|\vec x_s^{\T}\vec M_s(\vec v^*)\vec y_s\bigr| =\bigl|\vec u^{\T}\widehat{\vec M}_s\vec q\bigr| \leq 25N\sum_\ell
       \min\left\{\sigma_\ell,\frac{\varepsilon^2}{\sigma_\ell}\right\}.
\end{aligned}
\label{eq:posslp-singular-values}
\end{equation}
This estimate also holds for singular matrices. A zero singular value
contributes nothing.

Let $\mathcal E$ be the set of numbers $-\log_2\sigma$ where
$\sigma$ is a positive singular value of some $\widehat{\vec M}_s$. Put
$d(j)=\min_{c\in\mathcal E}|j-c|$, taking $d(j)=\infty$ when
$\mathcal E$ is empty. We have $|\mathcal E|\leq N$. For
$\varepsilon=2^{-j}$ and $\sigma=2^{-c}$,
\[
       \min\{\sigma,\nicefrac{\varepsilon^2}{\sigma}\}
           =\varepsilon\,2^{-|j-c|}.
\]
By~\eqref{eq:posslp-singular-values}, the residual of $\vec v^*$
under the fixed strategies is bounded by
\[
 \norminf{\vec r_{\vec x,\vec y}+\gamma\vec P_{\vec x,\vec y}\vec v^*
                   -\vec v^*}
   =\max_{s\in S}\bigl|\vec x_s^{\T}\vec M_s(\vec v^*)\vec y_s\bigr|
   \leq 25N^2\varepsilon\,2^{-d(j)}.
\]
The fixed-strategy operator is a $\gamma$-contraction with fixed point
$\vec z'$. Dividing the last bound by $1-\gamma$ bounds
$\norminf{\vec z'-\vec v^*}$. Substituting
in~\eqref{eq:posslp-residual} yields
\begin{equation}
       E(\vec z')\leq
       \frac{50N^2}{(1-\gamma)^2}\,\varepsilon\,2^{-d(j)}.
 \label{eq:posslp-gain}
\end{equation}

\smallskip
\noindent
\textbf{Number of updates.}
Put $C=1+\lceil\log_2(\nicefrac{50N^2}{(1-\gamma)^2})\rceil$.
If $\mathcal E$ is empty, the first strategy evaluation is exact.
Otherwise, by~\eqref{eq:posslp-gain} and the one-bit improvement,
the increase in $j$ is at least
\begin{equation}
      \min\{2k-j,\ \max\{1,\lfloor d(j)\rfloor-C\}\}.
 \label{eq:posslp-progress}
\end{equation}
Since $\mathcal E$ is fixed, we can count the updates over the
entire sequence by assigning each starting exponent $j$ to a closest
$c\in\mathcal E$. For each $c$, at most $4C+5$ distinct integers
lie within distance $2C+2$ of $c$. At larger distances each update
either reaches $2k$ or increases $j$ by at least $\nicefrac{|j-c|}{2}$.
For $D=2^h(2C+2)$, $h\in\bZ_{\geq0}$, consider the exponents
assigned to $c$ with $D\leq|j-c|<2D$. On each side of $c$ these
exponents lie in an interval of length $D$ and successive visits are
at least $\nicefrac{D}{2}$ apart. There are at most three visits on each side.
At distances larger than both $2C+2$ and $4k$, the update reaches
$2k$ immediately.
Thus $O(N(C+\log(k+2)))$ updates suffice. The algorithm only uses
the residual in~\eqref{eq:posslp-residual} to select $j'$. It never
computes $\mathcal E$ or any singular value.

To bound the running time on all inputs, report failure if the number
of updates would exceed
$20(N+1)(C+\lceil\log_2(2k+2)\rceil+2)$.
The preceding count shows that this cannot occur
under~\eqref{eq:posslp-scale-condition}. Upon reaching $j=2k$,
apply Lemma~\ref{lem:posslp-refine} with $\ell=14$ and
$\varepsilon=2^{-2k}=L^2$. This gives~\eqref{eq:posslp-scale-accuracy}.
For $k=0$ we go directly to this last step.

\smallskip
\noindent
\textbf{Running time.}
Let $n$ be the total binary encoding length of the game, $k$, and
the $\bar p_i$. Write $g_t$ for the number of distinct gates in the SLPs
after $t$ updates, counting shared gates only once. Repeated squaring
gives a polynomial bound on $g_0$. The dimensions of the LPs and
linear systems depend only on the game. For $\ell\in\{1,14\}$, the
total number of bits exchanged between the fixed-point algorithm
and its dyadic evaluation oracle in Lemma~\ref{lem:posslp-refine} is
polynomial in $|S|$ and $b=\lceil-\log_2(1-\gamma)\rceil$.
The strongly polynomial LP algorithm therefore bounds the number
of arithmetic operations and comparisons per update by a polynomial
in $n$ independent of $g_t$.
This includes the $O(\log(k+2))$ tests in the binary search for $j'$.

Each operation refers to its operands by their gate indices and adds
only constantly many gates. Hence for some polynomial $q$ we have
\[
    g_{t+1}\leq g_t+q(n),\qquad g_t\leq g_0+tq(n).
\]
Since $C$ and the number of updates are polynomially bounded in $n$,
every $\sPOSSLP$ query has polynomial encoding length. The same
bound holds for the final application of Lemma~\ref{lem:posslp-refine}.
This gives the claimed running time.
\end{proof}

\subsubsection*{Finding the Scales}

The difficulty in applying Lemma~\ref{lem:posslp-scaled-approximation}
is that we do not know which actions have positive probability and
which have positive slack. Increasing $w_i$ relaxes the bound on $a_i$
in~\eqref{eq:posslp-scale-condition} and tightens the bound on $b_i$.
Since $a_i b_i=0$, at most one of these bounds can be violated.
We treat the logarithms of the weights as prices. The extremal prices
theorem lets us find suitable weights even if we can tell which way to
adjust a price only at the indices with the largest nonnegative
shortfall. We must get the sign right at every such index, including ties.

\begin{theorem}[Extremal prices~{\cite[Theorem~2]{OpenAI2026LP}}]
\label{thm:posslp-extremal-prices}
Let $N,D_{\max}\geq1$ be integers. A hypothesis specifies a nonempty
set $I\subseteq\{1,\ldots,N\}$, signs $h_i\in\{-1,+1\}$, and integer
demands $A_i\in[-D_{\max},D_{\max}]$ for $i\in I$. There is a
deterministic algorithm that queries price vectors $\vec p\in\bQ^N$
and receives label vectors $\vec\ell\in\{-1,+1\}^N$. A hypothesis is
consistent with the answers if at each query, for every $i\in I$,
\[
 A_i-h_i\vec p(i)=\max_{j\in I}\{A_j-h_j\vec p(j)\}\geq0
       \quad\Longrightarrow\quad \vec\ell(i)=h_i.
\]
The algorithm returns $\vec p^*\in\bQ^N$ satisfying
$h_i\vec p^*(i)\geq A_i$ for all $i\in I$ of every consistent
hypothesis. Its bit complexity, including the query and answer bits
and excluding the cost of answering the queries, is polynomial in
$N$ and $\log(D_{\max}+1)$.
\end{theorem}

\begin{lemma}[Approximation with exponentially many bits of precision]
\label{lem:posslp-game-approximation}
Let $H$ be as in Lemma~\ref{lem:posslp-separation}. In polynomial time
with a $\sPOSSLP$ oracle we can compute a vector $\vec z$ of rationals
given by SLPs such that
\[
                 \norminf{\vec z-\vec v^*}\leq2^{-2H-14}.
\]
\end{lemma}

\begin{proof}
For the fixed choice of optimal distributions, put $m_i=a_i+b_i$ and
$I=\{i\mid m_i>0\}$. This set is nonempty since the probabilities
of each distribution sum to one. For $i\in I$ define
\[
 h_i=\begin{cases}
       +1 &\text{if }a_i>0,\\
       -1 &\text{if }b_i>0,
     \end{cases}
 \qquad
 A_i=H+4+\lfloor\log_2 m_i\rfloor.
\]
By complementarity and Lemma~\ref{lem:posslp-separation},
$2^{-H}\leq m_i\leq1$ for $i\in I$. Hence $4\leq A_i\leq H+4$.
We apply Theorem~\ref{thm:posslp-extremal-prices} with $D_{\max}=H+4$.
The hypothesis just defined is used only in the proof of correctness.

\smallskip
\noindent
\textbf{The precision needed for a price query.}
Given a query $\vec p$, set $\bar p_i=\lfloor\vec p(i)\rfloor$ and
$w_i=2^{\bar p_i}$. Write
\begin{equation}
 \rho=\max_{1\leq i\leq N}\max\{\nicefrac{a_i}{w_i},b_i w_i\}
      =\max_{i\in I}m_i w_i^{-h_i}.
 \label{eq:posslp-rho}
\end{equation}
Although $\rho$ is unknown, Lemma~\ref{lem:posslp-scaled-approximation}
guarantees success for every $L\geq\rho$ of the form $L=2^{-k}$,
$k\geq0$. First call the algorithm of that lemma with $k=H$.
If it succeeds, we have the desired approximation and terminate the
entire computation.

Otherwise we have a failure at $k=H$ and a success at $k=0$.
The latter is guaranteed because the call with $k=0$ only uses
Lemma~\ref{lem:posslp-refine}. Bisect the interval, retaining a
successful left endpoint and a failed right endpoint after each call.
After $O(\log(H+1))$ calls the endpoints are consecutive integers
$k,k+1$. Bisection needs only the two endpoint outcomes. In particular,
success need not be monotone in $k$, and is possible for $L<\rho$. Take $L=2^{-k}$ and use the
vector $\vec z$ returned at the left endpoint. Failure at the right
endpoint implies $\rho>\nicefrac{L}{2}$, and the successful call guarantees
\begin{equation}
           L<2\rho,\qquad
           \norminf{\vec z-\vec v^*}\leq\delta,\qquad
           \delta=2^{-14}L^2 .
 \label{eq:posslp-query-precision}
\end{equation}

\smallskip
\noindent
\textbf{Computing the labels.}
For every row action $a$ at $s$ with index $i$, compute
\[
 \widehat a_i=\max\{\vec x(a)\mid \vec x\in\cD(A),\
                \vec M_s(\vec z)^{\T}\vec x\geq-2\delta\vec 1\}.
\]
For a column action $b$ at $s$ with index $i$, compute
\[
 \widehat a_i=\max\{\vec y(b)\mid \vec y\in\cD(B_s),\
                \vec M_s(\vec z)\vec y\leq2\delta\vec 1\}.
\]
We claim that
\begin{equation}
           \widehat a_i\geq a_i,\qquad
           \widehat a_i b_i\leq4\delta .
 \label{eq:posslp-label-bound}
\end{equation}
The first inequality holds because the optimal distributions at
$\vec v^*$ are feasible by~\eqref{eq:posslp-matrix-error}.
For a feasible row distribution $\vec x$ we have
$\vec M_s(\vec v^*)^{\T}\vec x\geq-4\delta\vec 1$. Consequently,
\[
  \vec x(a)b_i
       \leq -\vec x^{\T}\vec M_s(\vec v^*)\vec y_s^*
       \leq 4\delta.
\]
The first inequality uses nonnegativity of all row slacks.
Similarly, for a feasible column distribution $\vec y$,
$\vec y(b)b_i\leq(\vec x_s^*)^{\T}\vec M_s(\vec v^*)\vec y
\leq4\delta$. Taking the respective maxima proves the claim.

Return the labels
\begin{equation}
 \vec\ell(i)=
   \begin{cases}
        +1 &\text{if }\nicefrac{\widehat a_i}{w_i}\geq \nicefrac{L}{16},\\
        -1 &\text{otherwise}.
   \end{cases}
 \label{eq:posslp-labels}
\end{equation}
To see consistency, for $i\in I$ write
\begin{align*}
 \log_2(m_i w_i^{-h_i})
   &=A_i-h_i\vec p(i)-(H+4)+\theta_i,\\
 \theta_i
   &=\log_2 m_i-\lfloor\log_2 m_i\rfloor
        +h_i\bigl(\vec p(i)-\bar p_i\bigr).
\end{align*}
Since $-1<\theta_i<2$, every index maximizing $A_i-h_i\vec p(i)$
over $I$ satisfies $m_i w_i^{-h_i}\geq\nicefrac{\rho}{8}$.
Fix any such index. If $h_i=+1$, then
\[
     \nicefrac{\widehat a_i}{w_i}\geq\nicefrac{a_i}{w_i}\geq\nicefrac{\rho}{8}>\nicefrac{L}{16}.
\]
If $h_i=-1$, then $b_iw_i\geq\nicefrac{\rho}{8}>\nicefrac{L}{16}$.
By~\eqref{eq:posslp-label-bound} we obtain
\[
        \frac{\widehat a_i}{w_i}
          \leq\frac{4\delta}{b_iw_i}
          \leq\frac{64\delta}{L}
          =\frac{L}{256}<\frac{L}{16}.
\]
In both cases~\eqref{eq:posslp-labels} gives the required sign. This
holds for all maximizers, including ties.

\smallskip
\noindent
\textbf{The final price vector.}
If no query has already given the desired approximation, the algorithm
of Theorem~\ref{thm:posslp-extremal-prices} returns $\vec p^*$ with
$h_i\vec p^*(i)\geq A_i$ for every $i\in I$. Put
$\bar p_i^*=\lfloor\vec p^*(i)\rfloor$ and $w_i^*=2^{\bar p_i^*}$.
In the logarithm above, $A_i-h_i\vec p^*(i)\leq0$ and the rounding
term $\theta_i$ is less than two. Thus
$\log_2(m_i(w_i^*)^{-h_i})<-H-2$ for all $i\in I$.
For $i\notin I$ both $a_i$ and $b_i$ are zero. Hence the weights
$w_i^*$ satisfy~\eqref{eq:posslp-scale-condition} for $L=2^{-H}$.
Lemma~\ref{lem:posslp-scaled-approximation} now gives the claimed
error bound.

The bit lengths of the prices and the number of queries are polynomial
in $N$ and $\log(H+5)$. Each query uses $O(\log(H+1))$ calls to
Lemma~\ref{lem:posslp-scaled-approximation} and at most $N$ additional
LPs. As $H$ has polynomial binary encoding length, the complete
algorithm runs in polynomial time with a $\sPOSSLP$ oracle.
\end{proof}

\begin{remark}
The label in~\eqref{eq:posslp-labels} can differ from $h_i$ at an
index that does not maximize $A_i-h_i\vec p(i)$. Consider a one-state
game with discount factor $\gamma=\nicefrac{1}{2}$, two rows, one
column, and scaled rewards $0$ and $-\nicefrac{1}{8}$, respectively.
The value is zero. Index the two rows by $1,2$ and the column by $3$.
Then $a_1=a_3=1$ and $b_2=\nicefrac{1}{8}$.

For the query $\vec p=(0,-10,0)^{\T}$, the only column must have
probability one, whereas~\eqref{eq:posslp-local-lp} requires this
probability to be at most $d_3=2^{-k}$. Hence every call with $k\geq1$
fails, and we obtain $L=1$ and $\delta=2^{-14}$. Write $z=\vec z(s)$,
so $|z|\leq\delta$. A row distribution assigning probability $u$ to
the second row is feasible in the LP defining $\widehat a_2$ if and
only if $-\nicefrac{u}{8}-\nicefrac{z}{2}\geq-2\delta$. Thus
\[
    \widehat a_2=16\delta-4z\geq12\delta,\qquad
    \frac{\widehat a_2}{w_2}\geq 2^{10}\cdot12\delta
       =\frac34>\frac{L}{16}.
\]
Consequently $\vec\ell(2)=+1$ although $h_2=-1$.
The three values of $A_i-h_i\vec p(i)$ are $H+4$, $H-9$, and $H+4$,
respectively. Theorem~\ref{thm:posslp-extremal-prices} therefore
requires the correct sign only at indices $1$ and $3$.
\end{remark}

\subsubsection*{Deciding the Exact Threshold}

\begin{proof}[Proof of Theorem~\ref{thm:srect-posslp-complete}]
For the scaled game and threshold, compute $H$ and $\vec z$
by Lemmas~\ref{lem:posslp-separation}
and~\ref{lem:posslp-game-approximation}. We have
\begin{equation}
    \vec v^*(\sinit)\geq\kappa
       \quad\Longleftrightarrow\quad
    \vec z(\sinit)\geq\kappa-2^{-H-1}.
 \label{eq:posslp-final-threshold}
\end{equation}
Indeed, if the value meets the threshold, the right-hand side holds
since $2^{-2H-14}<2^{-H-1}$. This includes equality. Otherwise the
value is at most $\kappa-2^{-H}$, so the right-hand side fails.
The comparison of the two rationals given by SLPs places $\sCSG$ in
$\sP^{\sPOSSLP}$.

By Meiburg~\cite[Theorem~17]{Meiburg2026}, every problem in
$\sP^{\sPOSSLP}$ reduces to $\sPOSSLP$ by a polynomial-time many-one
reduction. Composing with Theorem~\ref{thm:srect-concurrent-games}
gives the same upper bound for robust policy existence. Although the
reduction from RMDPs to CSGs changes the discount factor, the algorithm
allows any rational discount given in binary. Hence the upper bound also
holds for each fixed rational discount in $(0,1)$.
Lemma~\ref{lem:srect-posslp-hardness} gives the matching lower bounds.
\end{proof}

\subsection{Consequences for Other Decision Problems}

Consider a concurrent reachability game with winning and losing
terminals. The maximizing player aims to maximize the probability of
reaching a winning terminal. The game is \emph{stopping} if every pair
of strategies reaches a terminal almost surely from every nonterminal
state.

\begin{corollary}[Stopping concurrent stochastic games]
\label{cor:srect-stopping-games}
The reachability value-threshold problem for finite rational stopping
concurrent stochastic games is $\sPOSSLP$-complete.
\end{corollary}

\begin{proof}
The reachability games used in the proof of
Lemma~\ref{lem:srect-posslp-hardness} are stopping, since every play
reaches a terminal within $|S|$ steps. This proves $\sPOSSLP$-hardness.

For the upper bound we reduce to $\sCSG$ using the Hoffman--Veinott
transformation for transient games~\cite[Chapter~6]{Huang2016}.
Let $S_{\mathrm{nt}}$ be the set of nonterminal states, let
$g(s,a,b)$ be the one-step probability of reaching a winning terminal,
and write $Q(s,a,b)(t)=P(s,a,b)(t)$ for $s,t\in S_{\mathrm{nt}}$.
An initial terminal can be decided directly. On $S_{\mathrm{nt}}$,
find a rational solution to
\[
 h(s)\geq 1+\sum_{t\in S_{\mathrm{nt}}}Q(s,a,b)(t)h(t),\qquad h(s)\geq1
 \qquad(s\in S_{\mathrm{nt}},\ a\in A,\ b\in B_s).
\]
To see feasibility, let one player control both actions. The sets of states
from which this player can avoid absorption surely for $n$ steps decrease
with $n$. A nonempty stable set would admit a joint action at each of its
states that keeps all successors in the set, contradicting stopping.
Thus for some $n\geq1$ the maximum probability of avoiding absorption
for $n$ steps, over all initial states and all choices of joint actions,
is some $\eta<1$. Let $\tau$ be the first time a terminal is reached.
Conditioning on the history after each block of $n$ steps gives
\[
    \sup_{s\in S_{\mathrm{nt}}}\sup_{\mu,\nu}
        \Pr_s^{\mu,\nu}(\tau>kn)\leq\eta^k
        \qquad(k\geq1).
\]
Thus the worst-case expected time to absorption
$h_*(s)=\sup_{\mu,\nu}\mathbb E_s^{\mu,\nu}[\tau]$ is at most
$\nicefrac{n}{(1-\eta)}$. After any first joint action, the players can choose
their continuation strategies separately for each successor state.
Hence $h_*$ satisfies the inequalities for $h$. Linear programming
supplies a rational solution of polynomial bit length in polynomial time.

We now rescale the transition probabilities so that along each
nonterminal history the change in probability cancels the discount.
Set $K=1+\max_{s\in S_{\mathrm{nt}}}h(s)$ and
$\gamma=1-\nicefrac{1}{K}$. Give the discounted game one-step reward
$\nicefrac{g(s,a,b)}{h(s)}$ and transition probabilities
\[
    \widetilde P(s,a,b)(t)=\frac{Q(s,a,b)(t)h(t)}{\gamma h(s)}
    \qquad(t\in S_{\mathrm{nt}}).
\]
The inequalities for $h$ bound the row sums by
$\nicefrac{(h(s)-1)}{(\gamma h(s))}\leq1$. Send the remaining mass to a
zero-reward absorbing state. Fix any pair of strategies and use the same action distributions
on nonterminal histories in both games. A history of $n$ transitions
from $\sinit$ to $s$ that stays in $S_{\mathrm{nt}}$ has its probability
multiplied by
\[
  \prod_{i=0}^{n-1}\frac{h(s_{i+1})}{\gamma h(s_i)}
  =\frac{h(s)}{\gamma^n h(\sinit)}.
\]
Multiplying by the discounted reward $\nicefrac{\gamma^n g(s,a,b)}{h(s)}$
leaves $\nicefrac{g(s,a,b)}{h(\sinit)}$. Thus the expected reward at time $n$
including discount equals the original probability of first reaching
a winning terminal at time $n+1$, divided by $h(\sinit)$.
Summing over $n$ gives this same scaling for every strategy pair.
Since strategies correspond on all nonterminal histories, it suffices
to compare the discounted value with $\nicefrac{\kappa}{h(\sinit)}$ by
Theorem~\ref{thm:srect-posslp-complete}.
\end{proof}

\begin{remark}
The signed square root sum problem $\sSQRS$ asks whether
$\alpha=\sum_{i=1}^n\delta_i\sqrt{a_i}\geq0$ for positive binary
integers $a_i$ and signs $\delta_i\in\{-1,1\}$.
By Meiburg~\cite[Proposition~14]{Meiburg2026}, we can reduce the
strict positivity test for $-\alpha$ to an SLP with integer output
$z$. Then $\alpha\geq0$ if and only if $1-z>0$. Hence $\sSQRS$
reduces to both problems of Theorem~\ref{thm:srect-posslp-complete},
even under the restrictions of Lemma~\ref{lem:srect-posslp-hardness}.
\end{remark}

\section{Undecidability and Approximation of Non-Rectangular RMDPs}
Under static semantics, an observation at one state can inform a later
decision at another state. Discounting bounds the contribution of late
decisions to the value. At an exact threshold, however, a policy can be
required to make a particular choice after each of infinitely many histories.
Under the two game semantics, nature can choose again at each step and
Theorem~\ref{thm:semantics-rectangular-hulls} applies instead.

\subsection{Undecidability of the Exact Robust Value Threshold Problem}
\label{sec:nonrect-exact-undecidability}

The reduction uses words in $a_1^*\cdots a_d^*$, with $d\geq1$.
A tuple $\vec n=(n_1,\ldots,n_d)\in\mathbb N_0^d$ determines the word
$w_{\vec n}=a_1^{n_1}\cdots a_d^{n_d}$, where $\mathbb N_0=\{0,1,\ldots\}$.
Bell~\cite[Section~3.1]{Bell2022} uses these block lengths to encode
Diophantine equations in probabilistic automata. We use an automaton
that assigns a terminal score in $[-1,1]$ to each state. We will force
the policy to match the expected score on each word with the probability
of choosing a particular action. A single word with negative expected
score then rules out every policy.

\begin{theorem}[Undecidability of the robust value threshold]
\label{thm:nonrect-exact-undecidability}
Under static semantics, deciding $V_\cM^*(\sinit)\geq0$ is co-r.e.-hard
for non-rectangular RMDPs with two actions, discount $\nicefrac12$, and
rewards in $\{-1,0,1\}$.
\end{theorem}

A probabilistic automaton starts in a state drawn from its initial
distribution and applies the stochastic matrix $\vec M_j$ whenever it reads
$a_j$. The following lemma turns the requirement to match infinitely
many scores into a single robust threshold.

\begin{lemma}[Matching an automaton's terminal scores]
\label{lem:nonrect-polynomial-scores}
Let a finite automaton have a rational initial distribution, rational
stochastic letter matrices $\vec M_1,\ldots,\vec M_d$, and rational terminal scores
$r(q)\in[-1,1]$. Write $c_{\vec n}$ for its expected score on $w_{\vec n}$.
One can construct a rational non-rectangular RMDP with the restrictions
of Theorem~\ref{thm:nonrect-exact-undecidability} such that every policy
has value at most zero. A policy attains zero precisely when, for
every $\vec n$, it chooses terminal action~$1$ with probability
$c_{\vec n}$ on the controller branch's state sequence for $\vec n$,
averaging over its earlier actions. The optimal value is zero if all
$c_{\vec n}$ are nonnegative and strictly negative otherwise.
\end{lemma}
\begin{proof}
Two branches generate the same distribution of block lengths.
The reference branch contributes the automaton's score and the
controller branch subtracts the probability of terminal action~$1$.
If these quantities differ for any tuple, some choice of repeat
probabilities makes the weighted difference nonzero. Nature can then
choose its sign to make the return negative.

Nature fixes repeat probabilities $\theta_1,\ldots,\theta_d\in[0,1]$
and a sign parameter $\lambda\in[-1,1]$. From $\sinit$ a fair coin selects
one of two branches. Both pass through phases $1,\ldots,d$ in order.
Phase $j$ repeats with probability $\theta_j$ and otherwise advances.
On the reference branch the state also records the automaton state $q$,
drawn initially from its initial distribution. Each repeat reads $a_j$
using $\vec M_j$, and an advance leaves $q$ unchanged. The controller branch
has just one state $s_j$ per phase, so its history records the block lengths.

The last advance enters a terminal decision state on the controller
branch and a state recording $q$ on the reference branch. The next
transition leads to a state that pays $+1$ or $-1$ once and then enters
a zero-reward sink. The probability of $+1$ is $\nicefrac{(1+\lambda r(q))}{2}$
on the reference branch and $\nicefrac{(1-\lambda a)}{2}$ for terminal action
$a\in\{0,1\}$ on the controller branch. All earlier rewards are zero.
The two actions have identical transitions except at the terminal
decision state. Every row is affine in the parameters with rational
coefficients. For example, a repeat from $(j,q)$ to $(j,q')$ has probability
$\theta_j\vec M_j(q,q')$. For a halfspace description, substitute the
self-loop probability at $s_j$ for $\theta_j$, and one minus twice the
probability of $+1$ under terminal action~$1$ for $\lambda$, in the row
equations and parameter bounds. The two branches must have the same total
repeat probability in phase~$1$, so taking their state marginals
independently would enlarge the uncertainty set.

For each tuple $\vec n$, fix the sequence of states from $\sinit$
to the terminal decision state on the controller branch. On this
sequence, sample the actions according to $\pi$ through the terminal
decision. Let $p_{\vec n}$ be the probability that the terminal action
is~$1$. This defines $p_{\vec n}$ even for sequences of probability
zero under some parameters. Whenever the sequence has positive
probability, conditioning on it gives the same $p_{\vec n}$ because its
transition likelihood is independent of the intervening actions.
On the reference branch, conditional on
these block lengths, the automaton has read exactly $w_{\vec n}$.

Each branch has probability $\nicefrac{1}{2}$. Reaching its terminal state requires
one advance per phase, and the reward comes at time $d+2+\sum_j n_j$.
The return under the resulting transition vector $\vec u$ is therefore
\begin{equation}
 V_{M(\vec u)}^\pi(\sinit)
 = \frac{\gamma^{d+2}\lambda}{2}
    \prod_{j=1}^d(1-\theta_j)
    \sum_{\vec n\in\mathbb N_0^d}(c_{\vec n}-p_{\vec n})
       \prod_{j=1}^d(\gamma\theta_j)^{n_j}.
 \label{eq:nonrect-coefficient-series}
\end{equation}
A phase that repeats forever pays nothing. Taking $\lambda=0$ gives
return zero for every policy, so no policy can guarantee more.
For $(\theta_1,\ldots,\theta_d)\in(0,1)^d$ the factor multiplying
$\lambda$ outside the sum is positive. Since nature can choose either
sign, a policy guarantees zero only if the series vanishes on this cube. Its
coefficients are bounded and $\gamma<1$, hence the series is analytic
in a neighborhood of the origin. If it vanishes on the open cube, its mixed derivatives
vanish there and, by continuity, at the origin, where they determine every
coefficient. Conversely, if all coefficients vanish, the return is
zero for every choice of parameters, including the boundary. Consequently,
\begin{equation}
 V_\cM^\pi(\sinit)=0
 \quad\Longleftrightarrow\quad p_{\vec n}=c_{\vec n}
 \text{ for every }\vec n.
 \label{eq:nonrect-matching}
\end{equation}
When all $c_{\vec n}\geq0$, a policy that counts repeats can use each
$c_{\vec n}$ as its terminal action probability. A negative score defeats
every policy. Since the optimum is attained
(Problem~\ref{prob:threshold}), it is then strictly negative.
\end{proof}

\begin{proof}[Proof of Theorem~\ref{thm:nonrect-exact-undecidability}]
By the Diophantine representation theorem~\cite{DavisPutnamRobinson1961,Matiyasevich1971},
it is r.e.-complete to decide whether an integer polynomial $P$ has
a zero in $\mathbb N_0^d$. Put $q=2P^2-1$. For every such tuple $\vec n$,
$q(\vec n)$ is negative if $P(\vec n)=0$ and positive otherwise.

To obtain bounded scores, expand $q$ in the binomial basis by finite
differences and scale the coefficients by $\nicefrac{1}{L}$, where
\[
 q(\vec X)=\sum_{\vec k} b_{\vec k}\prod_{j=1}^d\binom{X_j}{k_j},
 \qquad L=\max\bigl(\{1\}\cup\{|b_{\vec k}|\mid b_{\vec k}\ne0\}\bigr).
\]
On each occurrence of $a_j$, the automaton tosses an independent fair
coin and counts heads in block $j$. It stores the counts up to the
degree of $q$ in each variable and enters a zero-score sink on overflow.
The terminal score at count vector $\vec k$ is $\nicefrac{b_{\vec k}}{L}$, with
missing coefficients set to zero. On $w_{\vec n}$ the expected score is
\[
 c_{\vec n}
 =\sum_{\vec k}\frac{b_{\vec k}}{L}
      \prod_{j=1}^d 2^{-n_j}\binom{n_j}{k_j}
 =\frac{q(\vec n)}{L\,2^{\sum_j n_j}}.
\]
For example, if $P(X)=X-1$, then
$q(X)=1-2\binom{X}{1}+4\binom{X}{2}$. With $L=4$, the empty word,
$a_1$, and $a_1^2$ have expected scores $\nicefrac{1}{4}$, $-\nicefrac{1}{8}$, and $\nicefrac{1}{16}$,
respectively. The score on $a_1$ cannot be an action probability.

The finite automaton is computable from $P$. By
Lemma~\ref{lem:nonrect-polynomial-scores}, the resulting RMDP has value
zero if $P$ has no nonnegative integer zero and strictly negative value
otherwise. This gives the required reduction from the complement.
\end{proof}

\begin{corollary}[Infinite memory needed for non-rectangular RMDPs]
\label{cor:nonrect-infinite-memory}
There is a non-rectangular RMDP whose optimal value is attained, but no
randomized FSC attains it.
\end{corollary}
\begin{proof}
We use the comparison of block lengths by geometric probabilities
from Daviaud et al.~\cite[Section~8.2]{DaviaudEtAl2021}. On $a^n b^m$,
select either the $a$'s or the $b$'s by a fair coin. Toss a coin on each
selected letter. Output zero on the first tail. If every toss is heads,
output $+1$ for the $a$'s and $-1$ for the $b$'s. The mean is
$\nicefrac{(2^{-n}-2^{-m})}{2}$. Running two copies independently and multiplying
their terminal outputs squares this mean, by the usual product construction
for probabilistic automata~\cite[Section~2]{Fijalkow2017}. The resulting
finite automaton has nonnegative mean on every word. For instance, the
means after squaring on $ab$ and $a^2b$ are $0$ and $\nicefrac{1}{64}$.
By~\eqref{eq:nonrect-matching}, on the controller branch after $n$ and
$m$ repeats an optimal policy must choose terminal action~$1$ with
positive probability exactly when $n\ne m$.

Fix both repeat probabilities at $\nicefrac{1}{2}$, so every pair of block lengths
occurs. After $n$ first-phase repeats, an FSC has one of finitely many
supports for its memory distribution. Each observed transition updates
this support by taking the union of possible memory successors over
positive-probability actions. Choose $i<j$ with equal supports and
continue both histories by an advance, $i$ second-phase repeats and a
final advance. They now allow the same terminal actions, although
$(i,i)$ forbids action~$1$ and $(j,i)$ requires it with positive probability.
\end{proof}
Theorem~\ref{thm:nonrect-effective-approximation} shows that FSCs can
nevertheless approach the optimal value arbitrarily closely.
Appendix~\ref{app:line-segment-memory} gives a ten-state example with
a line segment of transition vectors.

\subsection{Effective Approximation and Finite-State Controllers}
\label{sec:nonrect-fsc}
For any fixed precision, it suffices to remember histories up to a
finite horizon because the discounted tail bounds the effect of all
later actions. We use one encoding over the reals for two purposes.
On a finite tree of histories it gives an approximation to the
unrestricted value. On a given set of memory states it lets us decide
the following two exact threshold problems.

\begin{problem}[FSC evaluation]
    Given a non-rectangular RMDP $\cM$, a rational FSC $\mathcal C$
    specified by its tables, and a threshold $\kappa\in\bQ$, decide whether
    $V_\cM^{\mathcal C}(\sinit) \geq \kappa$.
\end{problem}
\begin{problem}[Bounded FSC existence]
    Given a non-rectangular RMDP $\cM$, a threshold $\kappa\in\bQ$, and
    a positive integer $k$ encoded in unary, decide whether there exists
    a randomized FSC $\mathcal C$ with at most $k$ memory states such that
    $V_{\cM}^{\mathcal C}(\sinit) \geq \kappa$.
    The probabilities in $\alpha$, $\sigma$, and $\tau$ may be arbitrary real numbers in $[0,1]$.
\end{problem}

We first encode the value of an FSC
$\mathcal C=(Q,\alpha,\sigma,\tau)$ as in Definition~\ref{def:fsc}. To also cover
finite horizons, we allow a designated set $F\subseteq Q$ of memory states at
which reward accumulation stops before the next action. Taking $F=\varnothing$
gives the usual infinite-horizon discounted reward.

\begin{lemma}[Real encoding of a finite-state controller]
\label{lem:nonrect-fsc-encoding}
Fix a finite memory set $Q$, a stopping set $F\subseteq Q$, and a rational
threshold $\kappa$. Suppose some entries of $\alpha,\sigma,\tau$ are fixed
rationals and the remaining entries are free. The existence of a completion
whose robust value from $\sinit$ is at least $\kappa$ can be encoded in
$\exists\forall\bR$ in polynomial time in the size of
the RMDP and the explicit FSC tables. When all entries in the FSC are fixed, the sentence is universal.
\end{lemma}
\begin{proof}
For a completion of the tables and a fixed $\vec u\in\cU$, the process
on $S\times Q$ is a Markov chain~\cite{DBLP:conf/uai/MeuleauKKC99,DBLP:conf/uai/Junges0WQWK018}. 
Write
$\operatorname{Val}_F(\mathcal C,\vec u,\vec v)$ for the
equations $\vec v(s,q)=0$ for $q\in F$ and, for $q\notin F$,
\[
 \vec v(s,q)=\sum_{a\in A}\sigma(s,q)(a)\left(
 R(s,a)+\gamma\sum_{s'\in S,\,q'\in Q}
 \vec u(s,a,s')\tau(q,s,a,s')(q')\vec v(s',q')\right).
\]
The right-hand side, including the zero rows, is a $\gamma$-contraction,
so its unique fixed point gives the expected discounted reward up to stopping.
Let $\vec x$ list the free entries and let $\Phi(\vec x)$ require
that $\alpha$, each $\sigma(s,q)$, and each $\tau(q,s,a,s')$ are probability
distributions. Substituting the fixed entries throughout, we obtain
\begin{equation}
\label{eq:nonrect-fsc-encoding}
 \exists\vec x\;\Bigl(\Phi(\vec x)\ \wedge\
 \forall\vec u,\vec v\;
 \Bigl[(\vec u\in\cU\ \wedge\
       \operatorname{Val}_F(\mathcal C,\vec u,\vec v))
 \ \Longrightarrow\ \sum_{q\in Q}\alpha(q)\vec v(\sinit,q)\geq\kappa
 \Bigr]\Bigr).
\end{equation}
The same $\vec u$ occurs in the equations for every memory state.
Membership in $\cU$ is given by the input halfspaces $ (\vec{D},\vec{b})$, and writing out the
value equations uses polynomially many terms. For a given rational FSC there are no free entries to quantify.
\end{proof}

Next, we consider approximating the optimal value $V_\cM^*(\sinit)$.
Write $V_T^*(\sinit)$ for the optimal value over timesteps $0,\ldots,T-1$.
Let $B_T=\nicefrac{R_{\max}\gamma^T}{(1-\gamma)}$, where
$R_{\max}=\max_{s,a}|R(s,a)|$. 
Given $\kappa,\varepsilon\in\bQ$ with $\varepsilon>0$,
the gap problem asks whether $V_\cM^*(\sinit)\geq\kappa$ under the promise that $|V_\cM^*(\sinit)-\kappa|\geq\varepsilon$.

\begin{theorem}[Effective approximation of non-rectangular RMDPs]
\label{thm:nonrect-effective-approximation}
The optimal value $V_\cM^*(\sinit)$ is uniformly computable, and the
gap problem is decidable. 
For every integer $T\geq0$,
\begin{equation}
    \left|V_\cM^*(\sinit)-V_T^*(\sinit)\right|\leq B_T,
    \label{eq:nonrect-truncation-bound}
\end{equation}
and some policy $\pi$ implemented by an FSC satisfies
$V_\cM^\pi(\sinit)\geq V_\cM^*(\sinit)-2B_T$.
\end{theorem}
\begin{proof}
For every policy and transition vector, the absolute value of the discounted
reward after the first $T$ steps is at most $\sum_{t= T}^{\infty}\gamma^tR_{\max}=B_T$
on every path. Every $T$-step policy extends to an infinite-horizon policy.
Taking expectations, infima over $\cU$, and suprema over policies therefore
gives~\eqref{eq:nonrect-truncation-bound}.

For $T>0$, take as memory states all histories $h_t$ from $\sinit$ with
$t<T$, together with one stopping state $q_f$. Set $F=\{q_f\}$ and
concentrate $\alpha$ on the root history $(\sinit)$. At a history $h_t$
ending in $s$, leave $\sigma(s,h_t)$ free. After action $a$ and successor
$s'$, the update $\tau(h_t,s,a,s')$ assigns probability one to the extended
history $(h_t,a,s')$ if $t+1<T$, and to $q_f$ otherwise. Fix unused rows to arbitrary Dirac distributions. The free rows now describe exactly the randomized
$T$-step policies. For $T=0$, take $Q=F=\{q_f\}$, giving value zero.

On this tree, backward substitution in $\operatorname{Val}_F$ gives a
continuous root value in the free rows and $\vec u$. Minimizing over
the compact polytope $\cU$ gives a continuous function of the free rows,
which attains its maximum on their compact product of probability simplexes. 
Hence
$V_T^*(\sinit)\geq\kappa$ holds exactly when the sentence
in~\eqref{eq:nonrect-fsc-encoding} holds for this controller.
It is decidable by the theory of the reals~\cite{SchaeferStefankovic2024}.
To extend an attaining controller beyond $T$, keep its memory at $q_f$ and
play any fixed action there. On the original infinite horizon it earns at
least $V_T^*(\sinit)-B_T\geq V_\cM^*(\sinit)-2B_T$.

Bisect $[-B_0,B_0]$ using the finite-horizon threshold test and enlarge the
resulting interval by $B_T$ at each end. Since $B_T\to0$ effectively,
this gives arbitrarily narrow rational enclosures of $V_\cM^*(\sinit)$.
For the gap problem, choose the least $T_\varepsilon$ with
$B_{T_\varepsilon}<\nicefrac{\varepsilon}{2}$. Test $T=0$ first, then double from $T=1$
and bisect if needed, using exact rational comparisons. Under the gap
promise,~\eqref{eq:nonrect-truncation-bound} ensures that the comparison of
$V_{T_\varepsilon}^*(\sinit)$ with $\kappa$ gives the required answer.
\end{proof}

\begin{remark*}[Complexity of the gap test]
Write $N=N(\cM,\kappa,\varepsilon)$ for the total binary input length and put
$T=T_\varepsilon$. The memory set has one state per decision node of the
unfolded policy tree and one stopping state. By
Lemma~\ref{lem:nonrect-fsc-encoding}, the sentence has polynomial length in
the size of the input with its tree unfolded. With at most two quantifier
blocks, it can be decided in polynomial space and deterministic exponential
time in that size~\cite[Section~2.1]{SchaeferStefankovic2024}. In particular,
a polynomial-size unfolding gives a $\sPSPACE$ upper bound.

For compact input, put $b=\max\{2,|S||A|\}$.  There are at most
$\sum_{t=0}^{T-1}(|S||A|)^t\le b^T$ decision nodes.  The horizon search
uses rationals of bit length polynomial in $N+T$, so the full procedure uses
\[
    (N+T)^{O(1)}b^{O(T)}\ \text{space}
    \qquad\text{and}\qquad
    2^{(N+T)^{O(1)}b^{O(T)}}\ \text{time}.
\]
Since $\log\max\{1,\nicefrac{2B_0}{\varepsilon}\}=O(N)$ and
$\gamma^T\le e^{-T(1-\gamma)}$, we have $T_\varepsilon\le 1+\nicefrac{O(N)}{(1-\gamma)}$.
For $\gamma$ bounded away from one, this gives exponential space and doubly
exponential time.  For arbitrary binary-encoded rational $\gamma$,
$1-\gamma\ge 2^{-O(N)}$, giving doubly exponential space and triply
exponential time.
\end{remark*}

\begin{corollary}
\label{cor:nonrect-exact-complete}
Under static semantics, the robust policy existence problem for
non-rectangular RMDPs is co-r.e.-complete, even under the restrictions
of Theorem~\ref{thm:nonrect-exact-undecidability}.
\end{corollary}
\begin{proof}
Theorem~\ref{thm:nonrect-exact-undecidability} gives hardness.
For membership, use
Theorem~\ref{thm:nonrect-effective-approximation} to enclose
$V_\cM^*(\sinit)$ in a rational interval, halving the requested width at each
step.  Halt when an upper endpoint falls strictly below $\kappa$.  The widths
tend to zero, so this happens exactly when $V_\cM^*(\sinit)<\kappa$.
\end{proof}

With a fixed memory bound, the controller tables themselves provide
the variables for an exact threshold test.

\begin{corollary}[Evaluation of an FSC]
\label{cor:nonrect-fsc-evaluation}
Deciding whether a given rational FSC meets the static threshold
$\kappa$ at $\sinit$ belongs to $\forall\bR$.
\end{corollary}
\begin{proof}
Apply Lemma~\ref{lem:nonrect-fsc-encoding} with $F=\varnothing$ and all
entries of $\alpha,\sigma,\tau$ fixed to the given probabilities.
\end{proof}

\begin{corollary}[Bounded FSC existence]
\label{cor:nonrect-fsc-existence}
Given a positive memory bound $k$ in unary, deciding whether some
FSC with at most $k$ memory states meets the static threshold $\kappa$
at $\sinit$ belongs to $\exists\forall\bR$.
\end{corollary}
\begin{proof}
Take $Q=\{1,\ldots,k\}$ and $F=\varnothing$ in
Lemma~\ref{lem:nonrect-fsc-encoding}, leaving all entries of
$\alpha,\sigma,\tau$ free to take real values. A smaller FSC can leave the
extra memory states unreachable. The explicit tables have polynomial size
in the input because $k$ is given in unary.
\end{proof}

\begin{lemma}[Hardness of policy evaluation]
\label{lem:nonrect-evaluation-hardness}
Evaluation of a given policy is $\forall\bR$-hard under polynomial-time
many-one reductions even with one action, discount $\gamma=\nicefrac{1}{2}$,
and threshold zero.
\end{lemma}
\begin{proof}
It is $\exists\bR$-complete to decide whether an explicit polynomial
of degree at most four is strictly positive somewhere in $(-1,1)^m$
\cite[Proposition~2.12]{SchaeferStefankovic2025}. By continuity, a
strict inequality holds somewhere in the closed box exactly when it
holds somewhere in its interior. Negating the polynomial, changing
variables affinely, and taking complements gives a $\forall\bR$-complete
problem. Given $f$ of degree at most four, is $f(\vec y)\geq0$
for all $\vec y\in[0,1]^m$?

We adapt the polynomial construction of Engelen et
al.~\cite[Lemmas~22 and~23]{EngelenEtAl2026}. Write $f=\sum_\ell c_\ell m_\ell$
as a sum of monomials with nonzero coefficients and put $C=1+\sum_\ell|c_\ell|$.
From the initial state, select branch $\ell$ with probability
$\nicefrac{|c_\ell|}{C}$ and send the remaining mass to a zero-reward sink.
Along the branch, a factor $y_j$ continues with probability $y_j$ and
otherwise enters the sink. Give each occurrence its own transition row
and equate the continuation probabilities of all occurrences of $y_j$.
Pad each branch to four steps with deterministic transitions. On success
it enters an absorbing state of value $\operatorname{sgn}(c_\ell)$,
which pays $(1-\gamma)\operatorname{sgn}(c_\ell)$ at every step.
All transient rewards are zero. The initial value of the unique policy
is therefore $\nicefrac{\gamma^5}{C}\,f(\vec y)$. The row equalities,
stochasticity, and the prescribed transitions give a polynomial-size
rational halfspace description. Taking the infimum over these transition vectors
tests precisely the universal inequality.
\end{proof}

\begin{lemma}[Hardness of memoryless policy existence]
\label{lem:nonrect-existence-hardness}
Deciding whether some $\pi\in\PiMR$ satisfies
$V_\cM^\pi(\sinit)\geq\kappa$ is $\exists\forall\bR$-hard even with
two actions, discount $\gamma=\nicefrac{1}{2}$, and threshold zero.
\end{lemma}
\begin{proof}
By Schaefer and \v{S}tefankovi\v{c}~\cite[Proposition~2.18]{SchaeferStefankovic2025},
it is $\exists\forall\bR$-complete to decide whether
\[
   \exists\vec x\in[0,1]^n\quad\forall\vec y\in[0,1]^m
   \quad f(\vec x,\vec y)\geq0
\]
for an explicitly given polynomial of degree at most four. The affine
change from $[-1,1]$ to $[0,1]$ has polynomial cost at this degree.
Set $\gamma=\nicefrac{1}{2}$ and $A=\{0,1\}$.
Give every occurrence $o$ of an existential variable its own state $s_o$,
and write $z_o=\pi(s_o)(1)$ for the probability of action $1$. For each
variable that occurs, choose one representative occurrence $r$.

We first describe a finite family of tests on a common state space, each
with the same initial state and absorbing states of values $-1,0,1$.
The evaluation test uses the monomial branches from the proof of
Lemma~\ref{lem:nonrect-evaluation-hardness}. At an existential occurrence $o$, action $1$ continues along the
branch and action $0$ enters the zero sink. Universal factors use tied
rows as before. Thus its value is a positive multiple of
$f(\vec x,\vec y)$ with each occurrence $o$ of $x_i$
replaced by $z_o$. For each nonrepresentative $o$ add two tests. Both
start by choosing $s_o$ or its representative $s_r$ with equal probability.
Action $0$ leads to the zero sink. In the first test, action $1$ at
$s_o$ leads to the absorbing state of value $1$, and action $1$ at
$s_r$ leads to the absorbing state of value $-1$. The second test
exchanges the signs. The two initial values are
$\pm\nicefrac{\gamma^2}{2}(z_o-z_r)$. A memoryless policy uses the same $z_o$
at $s_o$ whether it arrives along a monomial branch or in a comparison
test. Outside the occurrence states the actions coincide.
Unused transient rows lead to the zero sink in each test. All tests use
the same rewards, with absolute value at most $1-\gamma$.

It remains to put these tests in one convex polytope. Let $H$ index them,
with $e$ the evaluation test, and let $\vec\lambda\in\cD(H)$.
The transition vector on the test states is the mixture of the evaluation transition vector
$\vec u^e(\vec y)$ and the comparison transition vectors $\vec u^h$ with these weights.
It has a polynomial-size halfspace description. Indeed, $\vec u^e$ is affine
in $\vec y$, so the entries of $\vec\lambda(e)\vec u^e(\vec y)$ are
linear in $\vec\lambda(e)$ and $t_j=\vec\lambda(e)y_j$. Impose
$0\leq t_j\leq\vec\lambda(e)$. These constraints also give the zero summand
when $\vec\lambda(e)=0$. Store each $t_j$ and $\vec\lambda(h)$ as a transition
probability at its own unreachable state with two absorbing successors.
The mixture equations are then rational linear equalities in transition vector entries.

A mixed transition vector can enter one test and follow the transitions of another.
To control its value, add a component whose entry selects $h$ with
probability $\vec\lambda(h)$. From there it reaches an absorbing state of
value $\nicefrac{2}{\gamma^2}$ with probability $1-\vec\lambda(h)$ and the zero sink
otherwise. Tie these probabilities to the same transition vector entries as above.
The probability of reaching the positive absorbing state is the
probability that two independent draws from $\vec\lambda$
differ. The component thus has value $2(1-\sum_h\vec\lambda(h)^2)$.
A new initial state with reward zero splits equally between this
component and the test entry.

Fix $\pi\in\PiMR$ and choose $h$ of maximal weight. Write $\vec v$ and $\vec v_h$
for the value vectors on the test states under the mixture and under test
$h$, using the same $\vec y$ if $h=e$. Each induced transition
row differs from its row in test $h$ by at most $2(1-\vec\lambda(h))$ in
$L_1$ norm. Since $\norminf{\vec v_h}\leq1$, subtracting the two discounted
value equations gives
\[
 \norminf{\vec v-\vec v_h}
 \leq\gamma\norminf{\vec v-\vec v_h}+2\gamma(1-\vec\lambda(h)).
\]
Since $\gamma=\nicefrac{1}{2}$, the loss at the test entry is at most
$2(1-\vec\lambda(h))$. The added component covers this loss because
$\sum_{j\in H}\vec\lambda(j)^2\leq\vec\lambda(h)$. At the new initial state
both contributions have the same factor $\nicefrac{\gamma}{2}$. Thus passing
all pure tests guarantees a nonnegative value for every mixture.
Conversely, a failing pure test gives a negative value at the new
initial state since the added component then pays zero.

The two comparisons for each occurrence force $z_o=z_r$. The evaluation
test then requires $f(\vec x,\vec y)\geq0$ for every
$\vec y$. Conversely, any witness $\vec x$ supplies these
action probabilities and passes every test.

The construction has polynomial size.
\end{proof}

To ensure non-rectangularity even for a constant input polynomial,
in both reductions we add two unreachable states. Each moves to one
of two sinks with the same free probability of reaching the first sink.
This coupling leaves the initial value unchanged.

\begin{theorem}[Complexity of FSC evaluation and existence]
\label{thm:nonrect-fsc-complete}
For non-rectangular RMDPs, evaluation of a given rational MR policy or rational FSC
is $\forall\bR$-complete. 
Existence of an MR policy and existence of an
FSC with a unary memory bound are $\exists\forall\bR$-complete.
\end{theorem}
\begin{proof}
A one-state FSC is a memoryless randomized policy. Thus
Corollaries~\ref{cor:nonrect-fsc-evaluation} and~\ref{cor:nonrect-fsc-existence}
give both upper bounds, including the MR cases. In the one-action instances
of Lemma~\ref{lem:nonrect-evaluation-hardness}, a rational one-state FSC
implements the unique policy. For existence, use the MR instances of
Lemma~\ref{lem:nonrect-existence-hardness} and output the bound $k=1$.
\end{proof}

\section{Conclusion}
The scope of the dependencies between transition rows determines the
complexity of exact policy existence. When nature chooses each row
independently, the problem is $\sP$-complete. We can compute the exact
value and an optimal policy in polynomial time. Coupling the rows of
different actions at a state makes policy existence $\sPOSSLP$-complete
for every fixed rational discount factor in $(0,1)$. For these $s$-rectangular RMDPs,
a polynomial-time algorithm for exact policy existence would therefore
give one for $\sPOSSLP$ and conversely. Evaluating a given rational
memoryless randomized policy remains $\sP$-complete.

Coupling rows at different states allows a threshold to constrain the
policy after arbitrarily long histories. The value remains computable
to any prescribed precision, but exact comparison is co-r.e.-complete.

\subsection*{Implications for Other Objectives}

Both the polynomial-time algorithm for $(s,a)$-rectangular RMDPs and
the $\sPOSSLP$ upper bound for $s$-rectangular RMDPs use the strict
contraction of a discounted Bellman operator. In a stopping concurrent
reachability game, a bound on the expected time to absorption lets us
reduce to a discounted game (Corollary~\ref{cor:srect-stopping-games}).
For general reachability, parity, and limit-average objectives, a
self-loop can propagate a continuation value with coefficient one.
Under static semantics we can still transfer the lower bounds to all
three objectives by stopping a discounted run with probability
$1-\gamma$ at each step.

\begin{corollary}
\label{cor:nonrect-undiscounted-objectives}
Under static semantics, consider quantitative reachability, quantitative parity,
and expected limit-average reward, each with threshold $\nicefrac{1}{2}$.
Deciding whether the optimal value meets the threshold is
$\sPOSSLP$-hard for $s$-rectangular RMDPs and co-r.e.-hard for
non-rectangular RMDPs. In both cases two actions suffice, as do
two priorities for parity and rewards in $\{0,1\}$ for limit average.
\end{corollary}
\begin{proof}
Let $\cM$ be an RMDP with rational discount $\gamma\in(0,1)$
and rational threshold $\kappa$. Define
\[
 C=\max\{1,\max_{s,a}|R(s,a)-(1-\gamma)\kappa|\},
 \qquad h(s,a)=\frac12+\frac{R(s,a)-(1-\gamma)\kappa}{2C}.
\]
Then $h(s,a)\in[0,1]$. After action $a$ at state $s$, follow the original
transition with probability $\gamma$ and otherwise stop. On stopping,
enter a new absorbing goal $g$ with probability $h(s,a)$ and an absorbing
failure state with the remaining probability. Each original row is scaled
by $\gamma$ and extended by two fixed entries. Dividing the entries on
original successors by $\gamma$ recovers the original row, so the construction
preserves $s$-rectangularity as well as any coupling across states.
Substituting these rescaled entries into the original halfspace constraints
and fixing the two new entries gives a rational description of polynomial
size, computable in polynomial time.

Fix a policy $\pi$ and a static transition vector $\vec u$.
Conditional on continuing for the first $t$ steps, the history through
state $s_t$ has its original distribution. Thus the probability of reaching
$g$ is
\[
 (1-\gamma)\sum_{t=0}^{\infty}\gamma^t
     \mathbb E^\pi_{P_{\vec u},\sinit}[h(s_t,a_t)]
 =\frac12+\frac{1-\gamma}{2C}\bigl(V^\pi_{M(\vec u)}(\sinit)-\kappa\bigr).
\]
Policies correspond on histories before absorption. Since the affine map on
the right has positive slope, taking the infimum over transition vectors and
the supremum over policies maps the comparison with $\kappa$ to the comparison
with $\nicefrac{1}{2}$. The construction preserves the action set.
Hence Lemma~\ref{lem:srect-posslp-hardness} gives $\sPOSSLP$-hardness
with two actions for $s$-rectangular RMDPs. For non-rectangular RMDPs,
Theorem~\ref{thm:nonrect-exact-undecidability} and
Corollary~\ref{cor:nonrect-exact-complete} give co-r.e.-hardness
with two actions.

Finally, give $g$ priority zero and every other state priority one.
A run satisfies parity exactly when it reaches $g$. Giving reward one at
$g$ and zero elsewhere makes the limit-average reward the indicator of
the same event, so both objectives have the reachability value.
\end{proof}

\section*{AI Usage Statement}
OpenAI Codex assisted in writing.

\bibliography{references}

\appendix

\section{Infinite Memory on a Line Segment of Transition Vectors}
\label{app:line-segment-memory}

In the example of Wiesemann, Kuhn, and Rustem~\cite{WiesemannEtAl2013}, a
policy benefits from remembering one observation.  Their construction pays a
fixed bonus on an event whose probability is proportional to
$\theta(1-\theta)$, making an endpoint worst for the policy. Here the
policy receives a new observation at each decision. Whenever the counts
of the two outcomes differ, the more frequent outcome determines the
unique optimal action. One branch supplies these observations. A second branch pays
a bonus at interior parameter values so that an endpoint is worst for
every policy.

\begin{theorem}
\label{thm:nonrect-infinite-memory}
There is a ten-state RMDP with two actions, rational rewards,
$\gamma=\nicefrac{1}{2}$, and a non-rectangular line segment of transition vectors with
rational endpoints for which an optimal policy exists but no randomized
FSC is optimal under static semantics.
\end{theorem}
\begin{proof}
Nature fixes $\theta\in[0,1]$.  From $\sinit$ the process moves to $d$ or
$b$ with equal probability.  Only at $d$ does the action affect the
transitions.  Write $u_\theta=\nicefrac{(1+\theta)}{3}$.  Action $a_1$ moves to $w$
with probability $u_\theta$ and to $f$ otherwise.  Action $a_0$
interchanges the two probabilities.  State $w$ pays one, and both $w$ and
$f$ return to $d$.  From $b$ the process goes to $b_1$ with probability
$\theta$ and to $b_0$ otherwise.  From $b_1$ it goes to $h$ with
probability $1-\theta$ and to $\ell$ otherwise, while $b_0$ always goes to
$\ell$.  State $h$ pays four, and both $h$ and $\ell$ move to an absorbing
state $\bot$.  All other rewards are zero. Write $\vec u^\theta$ for the
resulting transition vector and $P_\theta=P_{\vec u^\theta}$ for its transition function.
Since every row is affine in $\theta$, the uncertainty set is
$\cU=\operatorname{conv}\{\vec u^0,\vec u^1\}$.
Substituting $P_\theta(b,a_0)(b_1)$ for $\theta$ gives rational linear constraints on
all rows.  In particular the same parameter fixes the rows at $b$ and $d$,
which could vary independently in the product of the state marginals.

\smallskip
\noindent\textbf{The worst transition vector is an endpoint.}
Index visits to $d$ by $t=0,1,\ldots$.  Set $Y_t=1$ if the action and
successor are $(a_1,w)$ or $(a_0,f)$, and set $Y_t=0$ otherwise.  Under
$P_\theta$, conditional on the past and the current action, $Y_t$ is
Bernoulli with parameter $u_\theta$.  Thus the evidence bits are
independent under each fixed transition vector.

Let $H_\pi(\theta)$ be the expected discounted return conditional on entering $d$,
with the discount clock reset at entry and the policy's history retained.
The control branch contributes $\nicefrac{\gamma H_\pi(\theta)}{2}$.
On the other branch, $h$ is reached with probability $\theta(1-\theta)$
and pays four at time three. Since $\nicefrac{\gamma}{2}=\nicefrac{4\gamma^3}{2}=\nicefrac{1}{4}$,
the return from $\sinit$ under $P_\theta$ is
\begin{equation}
    F_\pi(\theta)=\nicefrac{1}{4} H_\pi(\theta)+\nicefrac{1}{4}\theta(1-\theta).
    \label{eq:infinite-memory-total-value}
\end{equation}
Couple the control branches under $P_\theta$ and $P_\eta$ using the same
policy randomness, including for the initial action.  Generate each pair
of evidence bits by comparing the same uniform draw with $u_\theta$ and
$u_\eta$.  While the bits agree, so do the actions and observed states.
Each pair differs with probability $\nicefrac{|\theta-\eta|}{3}$. A union bound
over the first $t+1$ draws therefore bounds the probability of different
rewards at time $2t+1$ from $d$ by $\nicefrac{(t+1)|\theta-\eta|}{3}$.  As these rewards lie in $\{0,1\}$,
\[
    |H_\pi(\theta)-H_\pi(\eta)|
    \leq \frac{|\theta-\eta|}{3}\sum_{t=0}^{\infty}(t+1)\gamma^{2t+1}
    =\frac{8}{27}|\theta-\eta|.
\]
For a nearest endpoint $e\in\{0,1\}$, write $\delta=|\theta-e|$.
Since $\theta(1-\theta)\geq\nicefrac{\delta}{2}$, equation~\eqref{eq:infinite-memory-total-value}
gives
\[
 F_\pi(\theta)-F_\pi(e)
 \geq \left(\frac18-\frac{2}{27}\right)\delta
 =\frac{11}{216}\delta.
\]
Thus every policy has robust value $\min\{F_\pi(0),F_\pi(1)\}$.

\smallskip
\noindent\textbf{Optimal actions at the endpoints.}
The average of the two endpoint returns bounds each policy's
worst-case return from above. We maximize the average and show that a
symmetric policy attains it at both endpoints. Give $P_0$ and $P_1$
equal prior probability.  The initial action and
entry to $d$ reveal nothing about the endpoint.  At every reached history
at $d$, the policy's action probabilities cancel in the likelihood ratio.
As $u_0=\nicefrac{1}{3}$ and $u_1=\nicefrac{2}{3}$, each evidence bit equal to one doubles the
odds in favor of $P_1$ and each zero halves them.  After $N_1$ ones and
$N_0$ zeros the posterior odds are $2^{N_1-N_0}$.  If $p$ is the
posterior probability of $P_1$, the probabilities of reaching $w$ under
$a_1$ and $a_0$ are $\nicefrac{(1+p)}{3}$ and $\nicefrac{(2-p)}{3}$, respectively.

The action cannot affect the law of future evidence. At unequal counts,
choosing the worse action costs $\nicefrac{|2p-1|}{3}$ in expected reward at the next
step, with no possible gain at later visits. Thus maximizing the endpoint
average requires maximizing the conditional reward at each reached history.  Choose $a_1$ when $N_1>N_0$, $a_0$
when $N_1<N_0$, and each with probability $\nicefrac{1}{2}$ at ties.  Exchanging the
endpoints complements the evidence bits and exchanges the actions, giving
this policy the same return at both endpoints.  Its worst-case return
therefore equals the largest endpoint average.  Since every policy's
worst-case return is bounded by its endpoint average, this policy is
robust-optimal.  Every robust-optimal policy must also maximize that
average and must choose the unique maximizing action at every
positive-probability history with unequal counts.

Suppose such a policy is implemented by an FSC.  For each evidence word
$v$, let $C(v)$ be the support of its memory at the next visit to $d$.
Both bits have positive probability at either endpoint under either
action.  Given a bit and an action, the successor is determined. Take the
union of the possible memory updates over all positive-probability
actions on the way from $d$ to $w$ or $f$ and back to $d$. Thus each
bit induces a fixed map on memory supports.  There are only finitely many subsets.  Choose $i<j$ with
$C(1^{2i})=C(1^{2j})$ and append $2i+1$ zeros to both words.  The two
resulting supports agree, yet the first history has more zeros and the
second more ones.  They require opposite actions with probability one
from the same nonempty support, a contradiction.
\end{proof}

\end{document}